\documentclass[11pt,a4paper]{article}

\newcommand{\preprint}[1]{\begin{table}[t]  %%
             \begin{flushright}               %%
             {#1}                             %%
             \end{flushright}                 %%
             \end{table}}                     %%
\renewcommand{\title}[1]{\vbox{\center\LARGE{#1}}\vspace{5mm}}
\renewcommand{\author}[1]{\vbox{\center#1}\vspace{5mm}}
\newcommand{\address}[1]{\vbox{\center\em#1}}
\newcommand{\email}[1]{\vbox{\center\tt#1}\vspace{5mm}}

\renewcommand{\date}[1]{\vbox{\center#1}}

\usepackage{amssymb}
\usepackage{amsmath,bm}
\usepackage{amssymb}
\usepackage{graphicx}
\usepackage{amsfonts}         
\usepackage{fancybox}   

\usepackage{enumitem}

\usepackage{slashed}

\usepackage{epstopdf}
\usepackage[usenames,dvipsnames]{xcolor}%http://en.wikibooks.org/wiki/LaTeX/Colors
\usepackage[pagebackref, bookmarks={false}, pdfauthor={Mir-Matti}, pdftitle={HEE-Large-D}]{hyperref}
\hypersetup{colorlinks=true, linkcolor=darkblue, citecolor=red, filecolor=OliveGreen, urlcolor=blue, filebordercolor={.8 .8 1}, urlbordercolor={.8 .8 0}}%http://en.wikibooks.org/wiki/LaTeX/Hyperlinks
\usepackage{soul}%strike through text \st{} .  not in math mode.
\setstcolor{Red}

\usepackage{wrapfig}
\definecolor{jazzberryjam}{rgb}{0.65, 0.04, 0.37}
\definecolor{lust}{rgb}{0.9, 0.13, 0.13}
\definecolor{sandybrown}{rgb}{0.96, 0.64, 0.38}
\definecolor{mountainmeadow}{rgb}{0.19, 0.73, 0.56}
\definecolor{glaucous}{rgb}{0.38, 0.51, 0.71}
\definecolor{chromeyellow}{rgb}{1.0, 0.65, 0.0}
\definecolor{emerald}{rgb}{0.31, 0.78, 0.47}
\definecolor{deepsaffron}{rgb}{1.0, 0.6, 0.2}
\definecolor{darkgreen}{rgb}{0,0.4,0}
\definecolor{darkred}{rgb}{0.4,0,0}
\definecolor{darkblue}{rgb}{0,0,0.4}
\definecolor{lightblue}{rgb}{.6,.6,0.9}

\definecolor{uglybrown}{rgb}{0.8,  0.7,  0.5}

\definecolor{palatinatepurple}{rgb}{0.41, 0.16, 0.38}
\definecolor{celebrationcolor}{rgb}{0.75,  0.0,  0.9}

 \usepackage{mdframed}

\usepackage{framed}
\definecolor{shadecolor}{rgb}{0.90,0.90,0.90}

\usepackage{tkz-euclide}
\usepackage{makeidx}
\usepackage{cite}
\usepackage{bm}
\usepackage{geometry}
\usepackage{braket}
\usepackage[margin=20pt,small]{caption}

\usepackage[toc]{appendix}

\usepackage{tikz}
\usetikzlibrary{calc,decorations.markings,arrows.meta,shapes.misc,decorations.pathmorphing,calc,bending}

\usetikzlibrary{arrows.meta,shapes.misc,decorations.pathmorphing,calc,bending}

\tikzset{
  branch point/.style={cross out,draw=black,fill=none,minimum size=2*(#1-\pgflinewidth),inner sep=0pt,outer sep=0pt}, 
  branch point/.default=5
}
\tikzset{
  branch cut/.style={
    decorate,decoration=snake,
    to path={
      (\tikztostart) -- (\tikztotarget) \tikztonodes
    },
    }
  }

\input epsf

\newlength{\extraspace}
\newlength{\extraspaces}
\def\be{\begin{equation}}
\def\ee{\end{equation}}

\newcommand{\bea}{\begin{eqnarray}}
\newcommand{\eea}{\end{eqnarray}}

\def\II{\relax{I\kern-.10em I}}

\def\IB{\relax{\rm I\kern-.18em B}}

\def\ID{\relax{\rm I\kern-.18em D}}
\def\IE{\relax{\rm I\kern-.18em E}}
\def\IF{\relax{\rm I\kern-.18em F}}
\def\IG{\relax\hbox{$\inbar\kern-.3em{\rm G}$}}
\def\IGa{\relax\hbox{${\rm I}\kern-.18em\Gamma$}}
\def\IH{\relax{\rm I\kern-.18em H}}
\def\II{\relax{\rm I\kern-.18em I}}
\def\IK{\relax{\rm I\kern-.18em K}}
\def\inbar{\,\vrule height1.5ex width.4pt depth0pt}

\def\IR{\mathbb{R}}

\def\lp10{\ell_p^{10}}
\def\lp11{\ell_p^{11}}
\def\R11{R_{11}}

\def\frac#1#2{{#1 \over #2}}

\newdimen\tableauside\tableauside=1.0ex
\newdimen\tableaurule\tableaurule=0.4pt
\newdimen\tableaustep
\def\phantomhrule#1{\hbox{\vbox to0pt{\hrule height\tableaurule width#1\vss}}}
\def\phantomvrule#1{\vbox{\hbox to0pt{\vrule width\tableaurule height#1\hss}}}
\def\sqr{\vbox{%
  \phantomhrule\tableaustep
  \hbox{\phantomvrule\tableaustep\kern\tableaustep\phantomvrule\tableaustep}%
  \hbox{\vbox{\phantomhrule\tableauside}\kern-\tableaurule}}}
\def\squares#1{\hbox{\count0=#1\noindent\loop\sqr
  \advance\count0 by-1 \ifnum\count0>0\repeat}}
\def\tableau#1{\vcenter{\offinterlineskip
  \tableaustep=\tableauside\advance\tableaustep by-\tableaurule
  \kern\normallineskip\hbox
    {\kern\normallineskip\vbox
      {\gettableau#1 0 }%
     \kern\normallineskip\kern\tableaurule}%
  \kern\normallineskip\kern\tableaurule}}
\def\gettableau#1 {\ifnum#1=0\let\next=\null\else
  \squares{#1}\let\next=\gettableau\fi\next}

 \def\eqnn#1{\xdef #1{(\secsym\the\meqno)}\writedef{#1\leftbracket#1}%
 \global\advance\meqno by1\wrlabeL#1}
 \def\eqna#1{\xdef #1##1{\hbox{$(\secsym\the\meqno##1)$}}
 \writedef{#1\numbersign1\leftbracket#1{\numbersign1}}%
 \global\advance\meqno by1\wrlabeL{#1$\{\}$}}
 \def\eqn#1#2{\xdef #1{(\secsym\the\meqno)}\writedef{#1\leftbracket#1}%
 \global\advance\meqno by1$$#2\eqno#1\eqlabeL#1$$}

\global\newcount\itemno \global\itemno=0

\def\itemaut#1{\global\advance\itemno by1\noindent\item{\the\itemno.}#1}

\def\({\left(}
\def\){\right)}

\def\lsim{\mathrel{\mathstrut\smash{\ooalign{\raise2.5pt\hbox{$<$}\cr\lower2.5pt\hbox{$\sim$}}}}}
\def\gsim{\mathrel{\mathstrut\smash{\ooalign{\raise2.5pt\hbox{$>$}\cr\lower2.5pt\hbox{$\sim$}}}}}

\def\overleftrightarrow#1{\vbox{\ialign{##\crcr
     $\leftrightarrow$\crcr\noalign{\kern-0pt\nointerlineskip}
     $\hfil\displaystyle{#1}\hfil$\crcr}}}
     
     \def\overleftarrow#1{\vbox{\ialign{##\crcr
     $\leftarrow$\crcr\noalign{\kern-0pt\nointerlineskip}
     $\hfil\displaystyle{#1}\hfil$\crcr}}}

\usepackage[yyyymmdd,hhmmss]{datetime}
\newif{\ifeq}           % defines a new condition @eq tested by the conditional \ifeq
\eqtrue                 % if uncommented, declares @eq to be true
\newcounter{lecturecounter}
\usepackage[utf8]{inputenc}
\usepackage{comment}
\usepackage{float, xcolor}
\usepackage{physics}
\usepackage{ragged2e}
\usepackage{booktabs}
\usepackage{latexsym}
\usepackage{mathtools}

\usepackage{subcaption}
\usepackage{graphicx}
\usepackage{cleveref}
\usepackage{amsfonts,amsmath,bm}
\usepackage[toc]{appendix}
\ifxetex\usepackage{xunicode}\fi

\numberwithin{equation}{section}
\definecolor{darkgreen}{rgb}{0,0.5,0}
\definecolor{darkblue}{rgb}{0,0,0.6}

\hypersetup{
	citecolor=red,
	colorlinks=true,
	filecolor=red,
	linkcolor=blue,
	linktocpage=true,
	urlcolor=darkgreen
}

\newcount\hour
\newcount\minute
\newtoks\amorpm
\hour=\time\divide\hour by60
\minute=\time{\multiply\hour by60 \global\advance\minute by-\hour}
\edef\standardtime{{\ifnum\hour<12 \global\amorpm={am}%
		\else\global\amorpm={pm}\advance\hour by-12 \fi
		\ifnum\hour=0 \hour=12 \fi
		\number\hour:\ifnum\minute<10 0\fi\number\minute\the\amorpm}}
\edef\militarytime{\number\hour:\ifnum\minute<10 0\fi\number\minute}
\def\draftlabel#1{{\@bsphack\if@filesw {\let\thepage\relax
			\xdef\@gtempa{\write\@auxout{\string
					\newlabel{#1}{{\@currentlabel}{\thepage}}}}}\@gtempa
		\if@nobreak \ifvmode\nobreak\fi\fi\fi\@esphack}
	\gdef\@eqnlabel{#1}}
\def\@eqnlabel{}
\def\@vacuum{}
\def\draftmarginnote#1{\marginpar{\raggedright\scriptsize\tt#1}}

\def\draft{\oddsidemargin -.5truein
		\def\@oddfoot{\sl preliminary draft \hfil
			\rm\thepage\hfil\sl\today\quad\militarytime}
		\let\@evenfoot\@oddfoot \overfullrule 3pt
		\let\label=\draftlabel
		\let\marginnote=\draftmarginnote
		\def\@eqnnum{(\theequation)\rlap{\kern\marginparsep\tt\@eqnlabel}%
			\global\let\@eqnlabel\@vacuum}  }
	
	\def\preprint{\twocolumn\sloppy\flushbottom\parindent 2em
		\leftmargini 2em\leftmarginv .5em\leftmarginvi .5em
		\oddsidemargin -.5in    \evensidemargin -.5in
		\columnsep .4in \footheight 0pt
		\textwidth 10.in        \topmargin  -.4in
		\headheight 12pt \topskip .4in
		\textheight 6.9in \footskip 0pt
		\def\@oddhead{\thepage\hfil\addtocounter{page}{1}\thepage}
		\let\@evenhead\@oddhead \def\@oddfoot{} \def\@evenfoot{} }
	
	\def\numberbysection{\@addtoreset{equation}{section}
		\def\theequation{\thesection.\arabic{equation}}}
	
	\def\underline#1{\relax\ifmmode\@@underline#1\else
		$\@@underline{\hbox{#1}}$\relax\fi}

	\def\titlepage{\@restonecolfalse\if@twocolumn\@restonecoltrue\onecolumn
		\else \newpage \fi \thispagestyle{empty}\c@page\z@
		\def\thefootnote{\fnsymbol{footnote}} }
	
	\def\endtitlepage{\if@restonecol\twocolumn \else \newpage \fi
		\def\thefootnote{\arabic{footnote}}
		\setcounter{footnote}{0}}  %\c@footnote\z@ }

\catcode`@=12
\relax

\def\figcap{\section*{Figure Captions\markboth
		{FIGURECAPTIONS}{FIGURECAPTIONS}}\list
	{Figure \arabic{enumi}:\hfill}{\settowidth\labelwidth{Figure
			999:}
		\leftmargin\labelwidth
		\advance\leftmargin\labelsep\usecounter{enumi}}}
 \relax
\def\tablecap{\section*{Table Captions\markboth
		{TABLECAPTIONS}{TABLECAPTIONS}}\list
	{Table \arabic{enumi}:\hfill}{\settowidth\labelwidth{Table
			999:}
		\leftmargin\labelwidth
		\advance\leftmargin\labelsep\usecounter{enumi}}}
 \relax
\def\reflist{\section*{References\markboth
		{REFLIST}{REFLIST}}\list
	{[\arabic{enumi}]\hfill}{\settowidth\labelwidth{[999]}
		\leftmargin\labelwidth
		\advance\leftmargin\labelsep\usecounter{enumi}}}
 \relax
\makeatletter
\newcounter{pubctr}
\def\publist{\@ifnextchar[{\@publist}{\@@publist}}
\def\@publist[#1]{\list
	{[\arabic{pubctr}]\hfill}{\settowidth\labelwidth{[999]}
		\leftmargin\labelwidth
		\advance\leftmargin\labelsep
		\@nmbrlisttrue\def\@listctr{pubctr}
		\setcounter{pubctr}{#1}\addtocounter{pubctr}{-1}}}
\def\@@publist{\list
	{[\arabic{pubctr}]\hfill}{\settowidth\labelwidth{[999]}
		\leftmargin\labelwidth
		\advance\leftmargin\labelsep
		\@nmbrlisttrue\def\@listctr{pubctr}}}
 \relax
\makeatother
\newskip\humongous \humongous=0pt plus 1000pt minus 1000pt

\newif\ifdtup

\relax

\def\be{\begin{equation}}
	\def\ee{\end{equation}}
\def\ba{\begin{eqnarray}}
	\def\ea{\end{eqnarray}}

\def\cA{{\cal A}}

\def\cA{{\cal A}}

\def\IR{\relax{\rm I\kern-.18em R}}

\def\IR{\relax{\rm I\kern-.18em R}}
\def\IL{\relax{\rm I\kern-.18em L}}

\def\inv{^{\raise.15ex\hbox{${\scriptscriptstyle -}$}\kern-.05em 1}}

\def\cA{{\cal A}}

\def\bea{\begin{eqnarray}}
	\def\eea{\end{eqnarray}}

\definecolor{markcolor2}{rgb}{1,0,0}

\definecolor{markcolor3}{rgb}{0,1,0}

\newcommand{\morder}[1]{{\cal O}\left(#1 \right)}

\begin{document}
	
	\thispagestyle{empty}

	\title{\Large\bf\boldmath Holographic entanglement entropy at large dimensions and temperatures}

\vspace{35pt}	

\author{
Mir Afrasiar${}^{1}$ and
Matti J\"arvinen${}^{2}$

}
\address{
{\it ${}^1$Department of Physics, Shanghai University, 99 Shangda Road, Shanghai, 200444, China\\}
{\it ${}^2$ Institute of Theoretical Physics, Chinese Academy of Sciences, Beijing 100190, China}
}

\date{}			

\email{\href{mailto:mirhepth@gmail.com}{mirhepth@gmail.com}, \href{mailto:mattijarvinen@itp.ac.cn}{mattijarvinen@itp.ac.cn}
}

\abstract{
We study holographic entanglement entropy at high temperature and large spacetime dimensions in asymptotically AdS black hole backgrounds. We first extend the strip analysis of a previous article to generalized spherical entangling regions, obtaining a thermal volume contribution together with a term proportional to the area of the entangling boundary. Furthermore, we develop a construction for arbitrary smooth entangling regions, showing that the leading finite correction depends on the geometry of the region only through its boundary area. The coefficient of the area term is independent of the local shape in any number of dimensions and agrees with the corresponding strip result, while dependence on boundary curvature enters at subleading orders in the high-temperature expansion. Taking the number of dimensions to be large, this area coefficient is determined by the thermodynamic properties of the state.
}

\newpage
\tableofcontents

\newpage

\section{Introduction}\label{sec_intro}
Quantum entanglement has emerged as an important tool for probing the structure of quantum field theories, providing a measure of correlations between the degrees of freedom associated with a spatial subregion and those in its complement. In particular, entanglement entropy contains information about the underlying quantum state that is not generally accessible through local observables, making it useful for investigating strongly coupled systems, renormalization group flows, and critical phenomena \cite{Calabrese:2004eu,Nishioka:2009un,Rangamani:2016dms}. An important feature of entanglement entropy in quantum field theories is its dependence on the size and geometry of the entangling region. Short-distance contributions are typically governed by the boundary of the region, while the remaining contributions can encode the long-distance properties of the theory and the physical scales characterizing the state.

The AdS/CFT correspondence provides a particularly useful framework for studying entanglement entropy in strongly coupled quantum field theories using the dual gravitational description.  According to the Ryu-Takayanagi prescription \cite{Ryu:2006bv,Ryu:2006ef}, the entanglement entropy of a spatial subregion in a static holographic background is determined by the area of a minimal surface on a constant-time bulk slice, anchored on the entangling boundary and homologous to the subregion. The covariant generalization in \cite{Hubeny:2007xt} extends this prescription to time-dependent backgrounds, where the entropy is determined by the area of a bulk extremal surface dual to the corresponding boundary subregion. This geometric description allows the entanglement properties of strongly coupled quantum field theories to be studied in regimes where direct field-theoretical calculations are difficult. In particular, holographic entanglement entropy (HEE) has been widely studied in black hole backgrounds describing thermal states of the boundary theory, with the size and shape of the entangling region determining the profile of the corresponding extremal surface \cite{Nishioka:2009un,Rangamani:2016dms}.

The spatial symmetries of strips and spheres simplify the calculation of HEE, whereas for more general entangling regions the bulk extremal surfaces depend on several boundary coordinates, making their analysis more involved. It is therefore useful to identify regimes in which the leading contributions to the entanglement entropy can be expressed in terms of simple geometric quantities, such as the volume of the region and the area of its boundary, and to determine whether the associated coefficients depend on the local shape. When the theory or the state is characterized by an intrinsic length scale, the limit of large entangling regions provides a natural setting for investigating these questions through a systematic expansion in the size of the region.

Entanglement entropy for large subregions $A$ has been studied extensively in field theory. A region is large in this sense if its characteristic size is much greater than an intrinsic length scale of the theory, such as the length scale associated with an RG flow or the inverse temperature. In a conformal field theory (CFT) at temperature $T$, the relevant scale is $1/T$. Increasing the size of the region at fixed temperature is therefore equivalent to taking the high-temperature limit at fixed size.

A simple example is the HEE of a strip in a CFT at finite temperature. The strip has width $L$ in one spatial
direction and extends infinitely far in the transverse directions. For a field theory in $(3+1)$-dimensions, its entanglement entropy $S_\mathrm{EE}$ has the large-$L$ expansion \cite{Fischler:2012ca,Liu:2013una,Kundu:2016dyk,Erdmenger:2017pfh}\footnote{The strip is a special case where the higher order terms are exponentially suppressed at large subregion size. For other subregions, the corrections are suppressed by the inverse of the size.} 
\begin{equation}\label{eq:SELexp}
    S_\mathrm{EE}(L) = s V_2 L + S_0 + {\cal O}\left({\exp\left(-\sqrt{6} \pi T L\right)}\right)~,
\end{equation}
where $V_2$ denotes the (infinite) volume of the two-dimensional space transverse to the strip and $s$ is the usual thermal entropy density. The leading term is therefore the thermal entropy contained in the strip. In holography, it arises from the area of the black hole horizon. The same identification can also be made directly in field theory using a lattice formulation \cite{Jokela:2023rba}.

Our interest here is in the first subleading term $S_0$, which is independent of the strip width. For a general subregion $A$, the corresponding contribution takes the form $\alpha\,\operatorname{Area}(\partial A)$, where $\operatorname{Area}(\partial A)$ is the area of the boundary of $A$. This contribution is often referred to as the area term while the leading thermal contribution is referred to as the volume term. Along Lorentz-covariant RG flows, the area coefficient decreases from the UV to the IR, $\alpha_\mathrm{IR}<\alpha_\mathrm{UV}$ \cite{Casini:2012ei,Casini:2016udt}. This property, known as the ``area theorem'', is analogous to the two-dimensional $c$-theorem, which orders the central charges at the fixed points of an RG flow as $c_\mathrm{IR}<c_\mathrm{UV}$ \cite{Zamolodchikov:1986gt}, and to its higher-dimensional generalizations.

When Lorentz symmetry is broken, the area coefficient can instead increase along the flow. Several holographic systems exhibit this behavior \cite{Gushterov:2017vnr,Jeong:2022zea}. Examples include thermal states dual to black holes in a sufficiently large number of spacetime dimensions \cite{Gushterov:2017vnr,Giataganas:2021jbj}.

The number of dimensions also provides a useful expansion parameter on the gravity side. Although holography reduces the computation of entanglement entropy to a problem in classical gravity, finding the extremal surface can still require a challenging numerical calculation. Expanding in $1/D$, where $D$ is the bulk spacetime dimension, often makes it possible to obtain analytic results \cite{Emparan:2013xia,Emparan:2015hwa,Emparan:2015gva,Bhattacharyya:2015dva,Andrade:2015hpa,Dandekar:2016jrp,Herzog:2016hob,Rozali:2017bll,Andrade:2018zeb,Casalderrey-Solana:2018uag,Emparan:2020inr,Licht:2022rke,Jarvinen:2024vdi,Jarvinen:2026her} for various observables. This approach has also been applied to HEE, see \cite{Garcia-Garcia:2015emb,Colin-Ellerin:2019vst,Giataganas:2021jbj,Jain:2025xko} and references therein.

In particular, based on large-$D$ analysis \cite{Giataganas:2021jbj,Jain:2025xko} of the entanglement entropy of the strip, \cite{Jain:2025xko} proposed that, for a sufficiently large subregion $A$ at large $D$ in AdS backgrounds, the renormalized HEE obeys\footnote{Here we have corrected an error appearing in the early versions of \cite{Jain:2025xko}.}
\be \label{eq:SElargeAintro}
 S_\mathrm{EE}^\mathrm{ren}(A) \approx s\,\mathrm{Vol}(A)
 + \frac{\pi r_h^2}{d}
 \left(sT+\mu Q\right) \,\operatorname{Area}(\partial A)~.
\ee
Here $d=D-1$ is the spacetime dimension of the boundary theory, $r_h$ is the radius of the black hole, and $T$ is the Hawking temperature. The quantities $s$ and $Q$ are the entropy and charge densities, and $\mu$ is the chemical potential conjugate to $Q$. Thus the conjecture relates the boundary-area coefficient to thermodynamic quantities, specifically the enthalpy density $sT+\mu Q$. There are two expansions in \cref{eq:SElargeAintro}: we first take the size of $A$ to be large compared with $r_h$ at fixed $d$, and then expand the resulting coefficient in $1/d$. Note that, at fixed $\mu/T$, the large-region limit of \cref{eq:SElargeAintro} can equivalently be reached by raising the temperature at fixed region size.

The original derivation of \cref{eq:SElargeAintro} used AdS black holes dual to a $d$-dimensional CFT. Although no nontrivial CFTs are known in high spacetime dimension, the result may also have applications in lower dimensions. It was argued in \cite{Jain:2025xko}, following ideas from earlier work \cite{Soda:1993xc,Emparan:2013xia,Gouteraux:2011qh,Kulkarni:2012re,Kulkarni:2012in,Gursoy:2015nza,Betzios:2017dol,Betzios:2018kwn}, that the same large-$D$ description applies to certain low-dimensional holographic theories near criticality. Examples include holographic models of Yang--Mills theory \cite{Gursoy:2007cb,Gursoy:2007er,Gubser:2008ny} and holographic duals of spin models \cite{Gursoy:2010jh,Gursoy:2010kw}.

Schematic large-region expansions of the form \cref{eq:SElargeAintro} do appear in earlier literature,  but without specifying the coefficient of the subleading term \cite{Fischler:2012ca,Kundu:2016dyk}. Moreover, note that in the large-$D$ result given by \cref{eq:SElargeAintro}, the coefficient is independent of $A$. Actually, it has been observed \cite{Gushterov:2017vnr} by using the method of \cite{Liu:2013una} that the coefficient is the same for the strip and spherical subregions (even in the absence of the  large-$D$ limit), suggesting that, in fact, the coefficient is quite in general independent of the geometry.

The explicit calculation in \cite{Jain:2025xko} established \cref{eq:SElargeAintro} for an infinitely long strip. However, based on this explicit calculation, the argument was also expected to apply to subregions with smooth boundaries that curve in a fixed number of directions as $d$ increases, leaving open what happens when the number of curved directions also grows with $d$.   
A spherical region provides a natural test: its boundary curves in all $d-2$ tangential directions. This test was, in practice, already carried out in \cite{Gushterov:2017vnr}, which (using the methodology of \cite{Liu:2013una}) noted that the subleading terms of the strip and the sphere agree even at finite $d$. Despite this, we will repeat the analysis of spherical subregions here explicitly because this also provides insights for more complicated subregions.

Indeed, as it turns out, a direct derivation of the formula is also possible for uniformly scaled regions with sufficiently smooth boundaries. To establish the proof of the formula, following \cite{Liu:2013una}, we develop a large-region expansion of the extremal surface at fixed $d$. In principle, the construction can be continued to arbitrary order in the inverse size of $A$. Here we use it to determine the leading boundary-area contribution at large $d$.

The article is organized as follows. We review the computation of \cite{Jain:2025xko} for the strip case in \cref{wide_strip}. We then generalize this analysis to spherical subregions in \cref{sec_p_spherical}. Based on this analysis, we then give a general proof of \cref{eq:SElargeAintro} in \cref{sec:general}: we first analyze the large-size expansion at any value of $d$, and apply our findings in the limit of large $d$. Finally, we give conclusions and outlooks in \cref{sec_discussion}. 
The discussion in \cref{app_p_spherical} provides the details of the large-$R$ expansion for generalized $p$-spherical regions, while \cref{rho1_correction} contains a consistency check of higher-order contributions to the entanglement entropy for the spherical case.

\section{The simplest entangling regions}\label{review}
We first consider simple examples of entangling subregions, starting from a wide strip in \cref{wide_strip} and continuing to spherical subregions in \cref{sec_p_spherical}. Readers who are well familiar with HEE and are interested in the general proof of \cref{eq:SElargeAintro}, can jump directly to \cref{sec:general}.

\subsection{The wide strip at large $d$}\label{wide_strip}
We start by reviewing the main idea and the results from \cite{Jain:2025xko}. Simplifications in black hole backgrounds at large $D$, in general, stem from the fact that the black hole horizon region becomes parametrically narrow. For AdS black holes at large $D$, most of the black hole geometry is essentially identical to the empty AdS geometry. There is only a thin membrane whose width scales as $\sim 1/D$ close to the horizon where the geometry deviates from the empty AdS geometry \cite{Emparan:2013xia,Emparan:2015hwa,Bhattacharyya:2015dva}.

Analytic results can often be obtained at large $D$ by combining results from the horizon region with results from the region away from horizon \cite{Emparan:2015rva,Emparan:2020inr}. As was shown in \cite{Giataganas:2021jbj,Jain:2025xko}, this strategy also works for the HEE. In the case of an AdS black hole, the geometry extends from the black hole horizon to the AdS boundary. Therefore, following \cite{Jain:2025xko}, we call the two regions the near horizon (NH) and near boundary (NB) regions, which describe the nontrivial geometry close to the horizon and the empty AdS geometry, respectively. The specific result \cref{eq:SElargeAintro} also reflects the division into two regions as we now explain.

\begin{figure}
    \centering
    \includegraphics[width=0.6\linewidth]{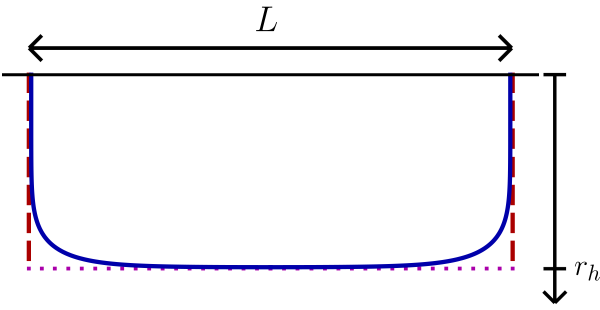}
    \caption{Schematic presentation of our method. For the entanglement entropy, we need the area of the Ryu--Takayanagi surface (blue curve), but as we argue in the text, it is enough to approximate it using a rectangular embedding (dashed red and dotted magenta lines).}
    \label{fig:embedding_schematic}
\end{figure}

In order to understand how the result described in \cref{eq:SElargeAintro} arises in the case of the strip, please see \cref{fig:embedding_schematic}. This figure shows, among other things, the extremal bulk Ryu-Takayanagi surface (blue curve) the area of which gives the HEE. Note that, as is typical for black holes at large $D$, this surface curves significantly only in the region close to the horizon.\footnote{Actually, the curve shown is the extremal surface for a $D=8$ AdS black hole, computed following \cite{Jain:2022csf}.} As $D$ grows, the bending of the surface becomes stronger and stronger so that the embedding approaches a rectangular form.

Recall that \cref{eq:SElargeAintro} is valid in the limit where we take both the number of dimensions $D$ and the width of the strip $L$ to be large---the latter is equivalent to the limit of large temperature because there are no additional scales in the setup.
As it turns out, in order to check the formula it is enough to replace the extremal surface (blue curve in \cref{fig:embedding_schematic}) by an exactly rectangular region, consisting of a section following the horizon (dotted magenta line) and a straight surface connecting the boundary and the horizon (dashed red lines). The difference between the area of the blue curve and the sum of the areas of the magenta and red lines turns out to be subleading with respect to the first term in \cref{eq:SElargeAintro} at large $L$ and also with respect to the second term when we subsequently take $D$ to be large. Therefore it is enough to study the area of the straight pieces.

As is standard in holography, thermal entropy is given by the area of the black hole. Therefore it is immediate that the area of the horizon piece in \cref{fig:embedding_schematic}, the dotted magenta line, gives the first term in \cref{eq:SElargeAintro}. The subleading term arises from the (properly regularized) area of the vertical dashed lines, after taking $D$ to be large. Moreover, only the area outside the horizon region turns out to be relevant. That is, the leading term in \cref{eq:SElargeAintro} arises solely from the NH region, whereas the subleading term arises solely from the NB region (see also \cite{Fischler:2012ca}).

In order to make these arguments more concrete we now review explicitly the computation \cite{Jain:2025xko} in the case of the strip in a neutral  AdS black hole geometry. This is also useful because the more general analysis we will carry out in this article will follow the same steps as this simple case. The metric reads
\be \label{eq:metricD}
 ds_D^2 = \frac{\ell^2}{r^2}\left(\frac{dr^2}{f(r)} - f(r)dt^2 + d\mathbf{z}^2\right)~,
\ee
where $\ell$ denotes the AdS radius, the spatial coordinates are $z_1, z_2, \ldots z_{d-1}$, $d=D-1$, and the blackening factor is
\be \label{eq:fexp}
 f(r) = 1 -\left(\frac{r}{r_h}\right)^d~.
\ee
One can also use the metric dimensionally reduced to (for example) five dimensions (see \cite{Gouteraux:2011qh,Gursoy:2015nza,Jain:2025xko}), but here we have chosen to work directly in the $D$-dimensional metric.

The first technical step is to show that the difference between the areas of the exact and rectangular embedding in \cref{fig:embedding_schematic} is subleading at large $D$ and $L$. This difference is given by
\begin{align}
\Delta \cA
=2 V_{d-2}{\ell}^{d-1}\,\Bigg[&\int_0^{r_*}\!\!dr\,\frac{1}{r^{d-1}\sqrt{f(r)}}  \Bigg(\frac{1}{\sqrt{1-\frac{r^{2d-2}}{r_*^{2d-2}}}}-\frac{r^{2d-2}}{r_*^{2d-2}} \frac{r_*^{d-1}}{r_h^{d-1}}\frac{1}{\sqrt{1-\frac{r^{2d-2}}{r_*^{2d-2}}}}-1\Bigg) &\nonumber\\
&-\int_{r_*}^{r_h}dr\frac{1}{r^{d-1}\sqrt{f(r)}}\Bigg]~ ,
\end{align}
where $V_{d-2}$ is the volume of the transverse directions and $r_*$ is the turning point of the exact embedding. In the first integral, the first, second, and third terms arise from the solid blue, dotted magenta, and dashed red lines in \cref{fig:embedding_schematic}, respectively. It is enough to study this expression to leading order at large $L$, which means that we can directly set $r_* \to r_h$. The result can be written as 
\be\label{eq:strip_area_difference}
\Delta\cA(r_*=r_h)=2 V_{d-2}\left(\frac{\ell}{r_h}\right)^{d-1}\frac{r_h}{d} \int_0^1 dw\, \frac{w^{2/d}}{w^2\sqrt{f(w)}}\left(\sqrt{1-w^{2-2/d}}-1\right)~,
\ee
where $w = (r/r_h)^d$ and $f(w) = 1-w$. The integral is finite as $d \to \infty$, so the difference is (neglecting the $d$-dependence in the trivial factor $(\ell/r_h)^d$)
\be
\Delta\cA(r_*=r_h)= \mathcal{O}\left(1/d\right)~,
\ee 
which is exactly what we wanted to show.

Therefore computing the entanglement entropy at large $D$ and $L$ boils down to summing the areas of the straight pieces in \cref{fig:embedding_schematic}. The dotted magenta line simply gives the area of the horizon, so the second nontrivial technical step is to evaluate the area of the vertical dashed red lines at large $D$.
This is given by
\be
 \cA_\mathrm{str} = 2 V_{d-2}\ell^{d-1}\,\int_{\epsilon}^{r_h}dr\,\frac{1}{r^{d-1}\sqrt{f(r)}}~.
\ee
It is divergent as the UV cutoff $\epsilon \to 0$. As usual, we renormalize by dropping the divergent term in this limit. However, as was pointed out in \cite{Jain:2025xko}, also the subleading term near the boundary becomes divergent as $d \to \infty$. To isolate the divergence, we add and subtract appropriate terms inside the integral, leading to the expression
\begin{align} \label{eq:stAreareg2}
\begin{aligned}
 \cA_\mathrm{str}^\mathrm{ren}
 &= 2 V_{d-2}\left(\frac{\ell}{r_h}\right)^{d-1}\frac{r_h}{d}\,\int_{0}^{1}dw\,\frac{w^{2/d}}{w^2}\left(\frac{1}{\sqrt{f(w)}}-\frac{1}{2}w-1\right) &\\ 
 &
 \ \ + V_{d-2}\left(\frac{\ell}{r_h}\right)^{d-1}\frac{r_h}{d}\int_0^1 dw\,\frac{w^{2/d}}{w} - \frac{2 V_{d-2}\ell^{d-1}}{(d-2)r_h^{d-2}}~,
\end{aligned}
\end{align}
where ``ren'' indicates that we dropped the divergent term $2 V_{d-2}\ell^{d-1}/((d-2)\epsilon^{d-2})$. After this, the renormalized integral on the first line is well-behaved as $d \to \infty$, and subleading. The leading piece arises from the other integral, i.e., the first term on the second line in \cref{eq:stAreareg2}, which can be evaluated analytically. Collecting the results,
\be \label{eq:Astrfinal}
 \cA_\mathrm{str}^\mathrm{ren} =   \frac{V_{d-2}\ell^{d-1}}{2r_h^{d-2}} + \morder{\frac{1}{d}}~.
\ee
The leading contribution to the integral arises from the region $e^{-d}\lesssim w \ll 1$, i.e., close to the UV boundary in the $w$-coordinates.

The result for the entanglement entropy \cite{Fischler:2012ca,Giataganas:2021jbj} is then found by adding the contribution from the dotted magenta piece in \cref{fig:embedding_schematic},
\be  \label{eq:EEstrip}
	S_\mathrm{EE}^\mathrm{ren} = \frac{1}{4G_D}\frac{V_{d-2}\ell^{d-1}}{r_h^{d-1}} L + \frac{1}{4G_D}\frac{V_{d-2}\ell^{d-1}}{2r_h^{d-2}} + \mathcal{O}\left(
	\frac{1}{d},
	\exp\left[-\sqrt{\frac{d(d-1)}{2}}\,
	\frac{L}{r_h}\right]
	\right)~.
\ee
Using the formulas for thermodynamics of the AdS black hole,
\be \label{eq:Tsdefs}
 T = \frac{d}{4\pi r_h}\ , \qquad s = \frac{1}{4G_D} \frac{\ell^{d-1}}{r_h^{d-1}}~,
\ee
this result agrees with \cref{eq:SElargeAintro}---note that $\operatorname{Area}(\partial A) = 2 V_{d-2}$.

We remark that the subleading term in \cref{eq:EEstrip}, which arose from \cref{eq:Astrfinal}, is by construction proportional to the coefficient of the subleading term in the near-boundary expansion of the blackening factor $f(w)$. Therefore, by using the standard holographic dictionary, it is the vacuum expectation value of the dual operator, which for the blackening factor is a specific combination of the components of the energy-momentum tensor: The subleading term in \cref{eq:EEstrip} is quite in general proportional to the difference between free and internal energy densities, i.e., the enthalpy density, which equals $sT+\mu Q$ for charged black holes. This motivates the expression for the subleading term in \cref{eq:SElargeAintro}. Here we reviewed the computation for neutral black holes, but the dependence on charge of this term may be checked by direct computation in charged black hole geometry \cite{Jain:2025xko}.

However, it is less clear that the expression \cref{eq:SElargeAintro} works for other regions than the strip. The generalization of the surfaces in \cref{fig:embedding_schematic} is clear: for general regions $A$, the magenta dotted surface will be replaced by the image of $A$ on the horizon, and the dashed red surfaces will be replaced by straight surfaces hanging from the boundary $\partial A$, forming a cylinder-like construction. But curvature effects due to nontrivial shape of $\partial A$ might break  the first of the two technical steps outlined above: the total area of the Ryu-Takayanagi embedding might not be well approximated by the area of the straight surfaces. By definition, for the result to hold one needs to take the temperature to be large (or equivalently $A$ to be large at fixed temperature), and because the area of the boundary of $A$ will enter the expression, some regularity conditions about the shape of $A$ are needed. If $A$ has self-similar structure, curvature effects are likely to be large, and a simple way to avoid this is to set a bound for the maximal curvature of $\partial A$ (which becomes more tight as $A$ is scaled to be larger). 

Despite these complications, it appears to be intuitively clear that \cref{eq:SElargeAintro} will hold also for such sufficiently simple general regions $A$. Actually, as we pointed out in the introduction, observations in \cite{Liu:2013una,Gushterov:2017vnr} strongly support this general expectation. Namely, the area terms of the strip and the sphere were seen to take the same form even without invoking the large-$D$ limit. This suggests that curvature does not affect the area term.

Despite this, it is instructive to generalize the analysis of the strip to spherical subregions. This will be the topic of the next subsection. However, as it turns out, it is also possible to simply prove the formula in \cref{eq:SElargeAintro} for a generic subsystem $A$. Drawing lessons from the computation for the spherical systems, we will give such a proof in \cref{sec:general}.

\subsection{Generalized $p$-spherical entangling regions}\label{sec_p_spherical}
As discussed in \cite{Gushterov:2017vnr}, the coefficient of the finite boundary-area term in the large-region expansion of the HEE agrees for a wide strip and a large sphere in the same black brane background at fixed $d$. To understand how this agreement arises and at which order the curvature of the entangling boundary enters the analysis, we consider entangling regions which are spherical along a subset of the spatial directions. This provides a natural interpolation between the strip and the fully spherical region, while allowing us to vary the number of curved directions explicitly.

We decompose the spatial part of the $D$-dimensional asymptotically AdS black hole metric and write
\begin{align}\label{bulk_metric_arbitrary_dim}
	ds_{D}^2
	=
	\frac{\ell^2}{r^2}
	\left(-
	f(r)\, dt^2
	+
	\frac{dr^2}{f(r)}
	+
	d\rho^2
	+
	\rho^2\, d\Omega_{p}^2+dy_{d-p-2}^2\right)~,\qquad
	0\leq p\leq d-2~.
\end{align}
Here, the conformal boundary is located at $r=0$, the black-hole horizon at $r=r_h$, and the blackening factor is given by $f(r)= 1-r^d/r_h^d $. In this background we consider a boundary subregion $A$ on a constant time slice defined by
\begin{align}
	0\leq \rho\leq R~,
	\qquad
	\vec y\in \mathbb R^{d-p-2}~.
\end{align}
Thus $p=0$ corresponds to a strip of width $L=2R$, whereas $p=d-2$ gives a ball of radius $R$ at the conformal boundary. Parametrizing the embedding surface by $\rho=\rho(r)$, one can obtain the area functional
\begin{align}
	{\cal A}_p
	=
	\ell^{d-1}\Omega_p V_{d-p-2}
	\int_{\epsilon}^{r_0}dr\,
	{\rho(r)^p\over r^{d-1}}
	\sqrt{
		{1\over f(r)}
		+
		\rho'(r)^{2}
	}~,
	\label{area_func_p}
\end{align}
where $\Omega_p$ is the area of the unit $p$-sphere and $V_{d-p-2}$ is the regulated volume of the flat transverse directions. Here $\ell$ denotes the AdS radius, $r_0$ is the turning point of the embedding in the bulk and $\epsilon$ is the UV cutoff.

Following the large-$R$ expansion developed in \cite{Liu:2013una} for spherical entangling regions in black hole backgrounds, one can extend the analysis to the generalized $p$-spherical regions considered here. As shown in \cref{app_p_spherical}, the leading term in the large-$R$ expansion at fixed $d$ and $r<r_h$ is independent of the holographic coordinate. Imposing the anchoring condition $\rho(0)=R$, we therefore write the embedding as
\begin{align}\label{rho_large_R_2}
	\rho(r)
	=
	R+\rho_{0}(r)+\frac{1}{R}\,\rho_{1}(r)+\cdots ~.
\end{align}
The embedding equation obtained from \cref{area_func_p} can be written in the form
\begin{align}
    \partial_r
	\left[
	{1\over r^{d-1}}
	{\rho'(r)\over {\sqrt{
 		{1\over f(r)}
 		+
 		\rho'(r)^{2}
 	}}}
	\right]
	-
	{p\over \rho(r)}
	{1\over r^{d-1}f(r){\sqrt{
 		{1\over f(r)}
 		+
 		\rho'(r)^{2}
 	}}}
	=0~.
	\label{EL_eom_p_H_reduced}
\end{align}
The first term coincides with the strip equation, while the second contains the dependence on the number of curved directions. Since $p/\rho(r)=p/R+{\cal O}(R^{-2})$ at fixed $d$, the second term is suppressed at large $R$, so the leading order equation for $\rho_0(r)$ is independent of $p$ (see \cref{app_p_spherical} for more details). Choosing the inward branch and imposing $\rho_0(0)=0$, in the large-region limit $r_0\to r_h$, one obtains
\begin{align}
	\rho_0(r)
	=
	-\int_0^r dy\,
	\frac{(y/r_h)^{d-1}}
	{\sqrt{f(y)}\sqrt{1-(y/r_h)^{2d-2}}}~.
	\label{rho0_solution_p}
\end{align}
Since the result is independent of $p$, the leading displacement thus coincides with that of a wide strip throughout the family. Curvature first affects the embedding through $\rho_1(r)/R$, whose equation is given in \cref{Espherical_R} in \cref{app_p_spherical}. For the complete spherical case $p=d-2$, in order to verify that the large-$R$ expansion remains regular at subleading orders, we examine the solution of this equation and its contribution to the subtracted area density in \cref{rho1_correction}.

Similar to the strip analysis in \cref{wide_strip}, one can now consider the difference $\Delta{\cal A}_p$ between the areas of the exact and rectangular embeddings for generalized $p$-spherical regions. The rectangular approximation consists of the image of $A$ on the horizon and the radial surface extending from $\partial A$ to the horizon. In the large-region limit $r_0\to r_h$, the area difference between the exact and rectangular embeddings takes the form
\begin{align}
	\Delta{\cal A}_p
	=
	\ell^{d-1}\Omega_p V_{d-p-2}
	\int_{\epsilon}^{r_h}dr\,\Delta\widetilde{\cal A}_p(r)~,
	\label{DeltaA_p_def}
\end{align}
where
\begin{align}
	\Delta\widetilde{\cal A}_p(r)
	={}&
	{\rho(r)^p\over r^{d-1}}
	\sqrt{{1\over f(r)}+\rho'(r)^2}
	+
	{\rho(r)^p\rho'(r)\over r_h^{d-1}}
	-
	{R^p\over r^{d-1}\sqrt{f(r)}}~.
	\label{DeltaAtilde_p}
\end{align}
The first term in \cref{DeltaAtilde_p} corresponds to the integrand of the area functional in \cref{area_func_p}, while the second and third terms subtract the contributions from the image of $A$ on the horizon and the radial surface at fixed $\rho=R$, respectively. Using \cref{rho_large_R_2}, one finds that the subtracted area density defined in \cref{DeltaAtilde_p} admits the following large-$R$ expansion
\begin{align}
	\Delta\widetilde{\cal A}_p(r)
	=
	R^p\,\Delta A_p(r)
	+
	{\cal O}\left(R^{p-1}\right)~,\label{DeltaAp_largeR}
\end{align}
where
\begin{align}
	\Delta A_p(r)
	=
	{1\over r^{d-1}}
	\sqrt{{1\over f(r)}+\rho_0'(r)^2}
	+
	{\rho_0'(r)\over r_h^{d-1}}
	-
	{1\over r^{d-1}\sqrt{f(r)}}~.
	\label{DeltaA_reduced_p}
\end{align}
As in the strip case, the leading UV divergence cancels between the first and last terms in \cref{DeltaA_reduced_p}, while curvature-dependent UV divergences can arise only at higher orders in the large-$R$ expansion of \cref{DeltaAp_largeR}, as discussed in \cref{app_p_area}.

Substituting \cref{rho0_solution_p} into \cref{DeltaA_reduced_p} and introducing the variable $w=(r/r_h)^d$, one recovers, at leading order in the large-$R$ expansion, the same radial integral as in \cref{eq:strip_area_difference}, with the geometric factor $2V_{d-2}$ replaced by $\Omega_p V_{d-p-2}R^p$. Consequently, the large-$d$ suppression of the area difference established for the strip in \cite{Jain:2025xko} extends to the entire family of generalized $p$-spherical regions, yielding
\begin{align}
	\Delta{\cal A}_p
	=
	\ell^{d-1}\Omega_p V_{d-p-2}
	R^p r_h^{2-d}\,
	{\cal O}\left({1\over d}\right)
	+
	{\cal O}\left(R^{p-1}\right)~.
	\label{DeltaA_p_large_d}
\end{align}
Hence, for the generalized $p$-spherical region, the difference between the extremal surface and its rectangular approximation remains parametrically suppressed at large $d$, up to the overall geometric factors.

The result in \cref{eq:SElargeAintro} therefore follows for the $p$-spherical regions $A$ considered here by the same construction used for the strip in \cref{fig:embedding_schematic}. At leading order in the large-region and large-$d$ limits, the entanglement entropy is determined by the combined area of the image of $A$ on the horizon and the radial surface extending from $\partial A$ to the horizon. The calculation proceeds as in \cref{wide_strip}, with the horizon and radial contributions proportional to $\operatorname{Vol}(A)$ and $\operatorname{Area}(\partial A)$, respectively.

\section{General subregions} \label{sec:general}
We now generalize the large-$R$ expansion of \cref{sec_p_spherical} to a boundary subregion with an arbitrary smooth shape following the analysis of \cite{Liu:2013una} and the analysis of spherical subregions in the previous section.

\subsection{Large-size expansion}
Let us consider a static asymptotically AdS black-hole geometry in $D = d+1$ bulk dimensions,
\begin{align}
 ds_{D}^{2}
 =
 {\ell^2\over r^2}
 \left[
 -g(r)\,dt^2
 +{dr^2\over f(r)}
 +d\rho^2
 +\rho^2 d\Omega_{d-2}^{2}
 \right]~,
 \label{general_BH_metric}
\end{align}
where the conformal boundary is located at $r=0$ and the regular non-extremal horizon at $r=r_h$, with $f(r_h)=0$ and $f(r)\to1$ as $r\to0$. Since the extremal surface is evaluated on a constant-time slice, the function $g(r)$ will not appear in the area functional below.

Let $\Omega=\{\theta^i\}$ denote coordinates on the unit $(d-2)$-sphere with metric $\gamma_{ij}$. We describe a smooth entangling surface by choosing a polar origin such that each angular direction $\Omega$ intersects the surface at a single radial distance \cite{Liu:2013una}. That is,  for simplicity we assume that the subregion $A$ is bounded and also star-shaped for some choice of the origin of the coordinate system. However, it is not difficult to see that our results also apply to subregions (with smooth boundaries) that are not star-shaped. Given the results of the previous section, we expect that our proof can also be extended to subregions that are not bounded. However, this could potentially lead to divergences in the angular derivatives below, which would need to be analyzed, and we are not trying to do this analysis here.

The boundary profile of the embedding can then be parametrized as
\begin{align}
	\rho(0,\Omega)
	=
	R\,\rho_{\ell}(\Omega)~,
	\label{general_boundary_shape}
\end{align}
where the dimensionless function $\rho_{\ell}(\Omega)$ specifies the shape and is held fixed as the overall scale $R$ is taken large. The bulk extremal Ryu-Takayanagi surface is parametrized by $\rho=\rho(r,\Omega)$, where angular derivatives are contracted with the unit-sphere metric, such that $(\partial_{\Omega}\rho)^2=\gamma^{ij}\partial_i\rho\,\partial_j\rho$. Now, using $\{r,\theta^i\}$ as coordinates on the extremal surface, the induced metric on the embedding is obtained as
\begin{align}
 h_{rr}
 &=
 {\ell^2\over r^2}
 \left[
 {1\over f(r)}
 +\left(\partial_r\rho\right)^2
 \right]~,
 \nonumber\\
 h_{ri}
 &=
 {\ell^2\over r^2}
 \left(\partial_r\rho\right)
 \left(\partial_i\rho\right)~,
 \nonumber\\
 h_{ij}
 &=
 {\ell^2\over r^2}
 \left[
 \rho^2\gamma_{ij}
 +\left(\partial_i\rho\right)
 \left(\partial_j\rho\right)
 \right]~.
 \label{general_induced_metric}
\end{align}
Subsequently, the determinant of the induced metric gives the area functional as
\begin{align}
 {\cal A}
 =
 \ell^{d-1}
 \int dr\,d^{d-2}\Omega\,
 {\rho^{d-2}
 \over r^{d-1}}
 \sqrt{
 \left(\partial_r\rho\right)^2
 +{1\over f(r)}
 \left[
 1+{\left(\partial_{\Omega}\rho\right)^2\over\rho^2}
 \right]
 }~,
 \label{general_shape_area}
\end{align}
where $d^{d-2}\Omega \equiv \sqrt{\det \gamma}\, \prod_i\,d\theta^i$.

Following the ansatz utilized in \cref{sec_p_spherical}, we insert directly an $r$-independent leading term, while retaining its dependence on the boundary angles through the shape function $\rho_{\ell}(\Omega)$ and expand the embedding as
\begin{align}
 \rho(r,\Omega)
 =
 R\,\rho_{\ell}(\Omega)
 +\rho_0(r,\Omega)
 +{\cal O}\!\left(R^{-1}\right)~.
 \label{general_shape_large_R}
\end{align}
The boundary anchoring condition in \cref{general_boundary_shape} therefore implies
\begin{align}
 \rho_0(0,\Omega)=0~.
 \label{general_rho0_boundary}
\end{align}
Consequently, the extremal surface bends inward with $\rho_0<0$ as $r$ increases away from the boundary. At large $R$, the different factors appearing in \cref{general_shape_area} behave as
\begin{align}
 \rho^{d-2}
 &=
 R^{d-2}\rho_{\ell}^{\,d-2}
 \left[1+{\cal O}\!\left(R^{-1}\right)\right]~,
 \nonumber\\
 \partial_r\rho
 &=
 \partial_r\rho_0
 +{\cal O}\!\left(R^{-1}\right)~,
 \nonumber\\
 {\left(\partial_{\Omega}\rho\right)^2\over\rho^2}
 &=
 {\left(\partial_{\Omega}\rho_{\ell}\right)^2\over\rho_{\ell}^{\,2}}
 +{\cal O}\!\left(R^{-1}\right)~.
 \label{general_shape_large_R_terms}
\end{align}
In particular, angular derivatives of $\rho_0$ enter only at subleading order. This is the direct analogue of the simplification found in \cref{sec_p_spherical}, where the leading nontrivial equation reduced to an ordinary first-order problem in the holographic direction. For convenience, let us define
\begin{align}
 {\cal W}(\Omega)
 \equiv
 \sqrt{
 1+
 {\left(\partial_{\Omega}\rho_{\ell}\right)^2\over
 \rho_{\ell}^{\,2}}
 }~,
 \label{general_W_definition}
\end{align}
for which the leading contribution to the area, given in \cref{general_shape_area}, becomes
\begin{align}
 {\cal A}^{(0)}
 =
 \ell^{d-1}R^{d-2}
 \int d^{d-2}\Omega\,
 \rho_{\ell}^{\,d-2}
 \int {dr\over r^{d-1}}
 \sqrt{
 \left(\partial_r\rho_0\right)^2
 +{{\cal W}(\Omega)^2\over f(r)}
 }~.
 \label{general_shape_leading_area}
\end{align}
Thus, for every fixed angular position, the leading equation reduces to the same one-dimensional variational problem in $r$. The information regarding the boundary shape enters only through the $r$-independent quantities $\rho_{\ell}(\Omega)$ and ${\cal W}(\Omega)$.

Since the integrand in \cref{general_shape_leading_area} depends on $\rho_0$ only through $\partial_r\rho_0$, the corresponding momentum is conserved. The equation of motion can therefore be obtained as
\begin{align}
 {\rho_{\ell}^{\,d-2}\over r^{d-1}}
 {\partial_r\rho_0\over
 \sqrt{
 \left(\partial_r\rho_0\right)^2
 +{{\cal W}^2\over f(r)}
 }}
 =
 C(\Omega)~,
 \label{general_rho0_first_integral}
\end{align}
where $C(\Omega)$ is independent of $r$. Solving this equation algebraically for $\left(\partial_r\rho_0\right)^2$ gives
\begin{align}
	\left(\partial_r\rho_0\right)^2
	=
	\frac{
		{\cal W}(\Omega)^2 r^{2(d-1)}
	}{
		f(r)
		\left[
		\displaystyle
		\frac{\rho_{\ell}^{\,2(d-2)}}{C(\Omega)^2}
		-
		r^{2(d-1)}
		\right]
	}~.
	\label{general_rho0_squared}
\end{align}
The combination $\rho_{\ell}^{\,2(d-2)}/C(\Omega)^2$ therefore naturally defines a radial scale, which we denote by $r_c(\Omega)$ through
\begin{align}
	r_c(\Omega)^{2(d-1)}
	=
	\frac{\rho_{\ell}^{\,2(d-2)}}{C(\Omega)^2}~.
	\label{general_zc_definition}
\end{align}
Since the extremal surface bends inward as one moves into the bulk, we choose the branch $\partial_r\rho_0<0$, for which $C(\Omega)<0$, and \cref{general_zc_definition} may accordingly be written as
\begin{align}
	C(\Omega)
	=
	-{\rho_{\ell}^{\,d-2}\over r_c(\Omega)^{d-1}}~.
	\label{general_integration_constant}
\end{align}
Using this parametrization, the first-order equation in \cref{general_rho0_squared} becomes
\begin{align}
	\partial_r\rho_0(r,\Omega)
	=
	-{\cal W}(\Omega)
	{r^{d-1}\over
		\sqrt{f(r)}
		\sqrt{
			r_c(\Omega)^{2(d-1)}-r^{2(d-1)}
	}}~.
	\label{general_rho0_prime}
\end{align}
The radial scale $r_c(\Omega)$ identifies the point at which the leading large-$R$ outer solution becomes singular through the vanishing of the second square root in the denominator of \cref{general_rho0_prime}. For a sufficiently large entangling region, this breakdown must occur upon entering the near-horizon region. Therefore, as we are expanding at large $R$, the corresponding scale is fixed by the black-hole horizon as $r_c(\Omega)=r_h$. Consequently, the leading correction then satisfies
\begin{align}
	\partial_r\rho_0(r,\Omega)
	=
	-{\cal W}(\Omega)
	{\left(r/r_h\right)^{d-1}\over
		\sqrt{f(r)}
		\sqrt{
			1-\left(r/r_h\right)^{2(d-1)}
	}}~.
	\label{general_rho0_prime_fixed}
\end{align}
Accordingly, the leading solution is therefore given by
\begin{align}
 \rho_0(r,\Omega)
 =
 -{\cal W}(\Omega)
 \int_0^r dy\,
 {\left(y/r_h\right)^{d-1}\over
 \sqrt{f(y)}
 \sqrt{
 1-\left(y/r_h\right)^{2(d-1)}
 }}~.
 \label{general_rho0_solution}
\end{align}
Isolating the $r$-dependent profile, in the above expression, as
\begin{align}
 \rho_0^{(S)}(r)
 \equiv
 -\int_0^r dy\,
 {\left(y/r_h\right)^{d-1}\over
 \sqrt{f(y)}
 \sqrt{
 1-\left(y/r_h\right)^{2(d-1)}
 }}~,
 \label{general_spherical_profile}
 \end{align}
 and utilizing the function ${\cal W}(\Omega)$ defined in \cref{general_W_definition}, one obtains the factorized result
\begin{align}
 \rho_0(r,\Omega)
 = {\cal W}(\Omega)\,\rho_0^{(S)}(r) = 
 \sqrt{
 1+
 {\left(\partial_{\Omega}\rho_{\ell}\right)^2\over
 \rho_{\ell}^{\,2}}
 }
 \,\rho_0^{(S)}(r)~.
 \label{general_rho0_factorized}
\end{align}
Note that setting $r_h=1$, \cref{general_rho0_solution,general_rho0_factorized} reproduce the corresponding expressions obtained in \cite{Liu:2013una}. Furthermore, for the spherical profile $\rho_{\ell}(\Omega)=1$, one has ${\cal W}(\Omega)=1$, and $\rho_0^{(S)}(r)$ reduces precisely to the leading correction obtained in \cref{sec_p_spherical}, justifying the superscript $S$ in \cref{general_spherical_profile}. The result therefore shows that the dependence on the holographic coordinate at order ${\cal O}(R^0)$ is universal, while the information about the general boundary shape appears only through the multiplicative angular factor ${\cal W}(\Omega)$.

\begin{figure}[t]
	\centering
	\includegraphics[width=0.8\linewidth]{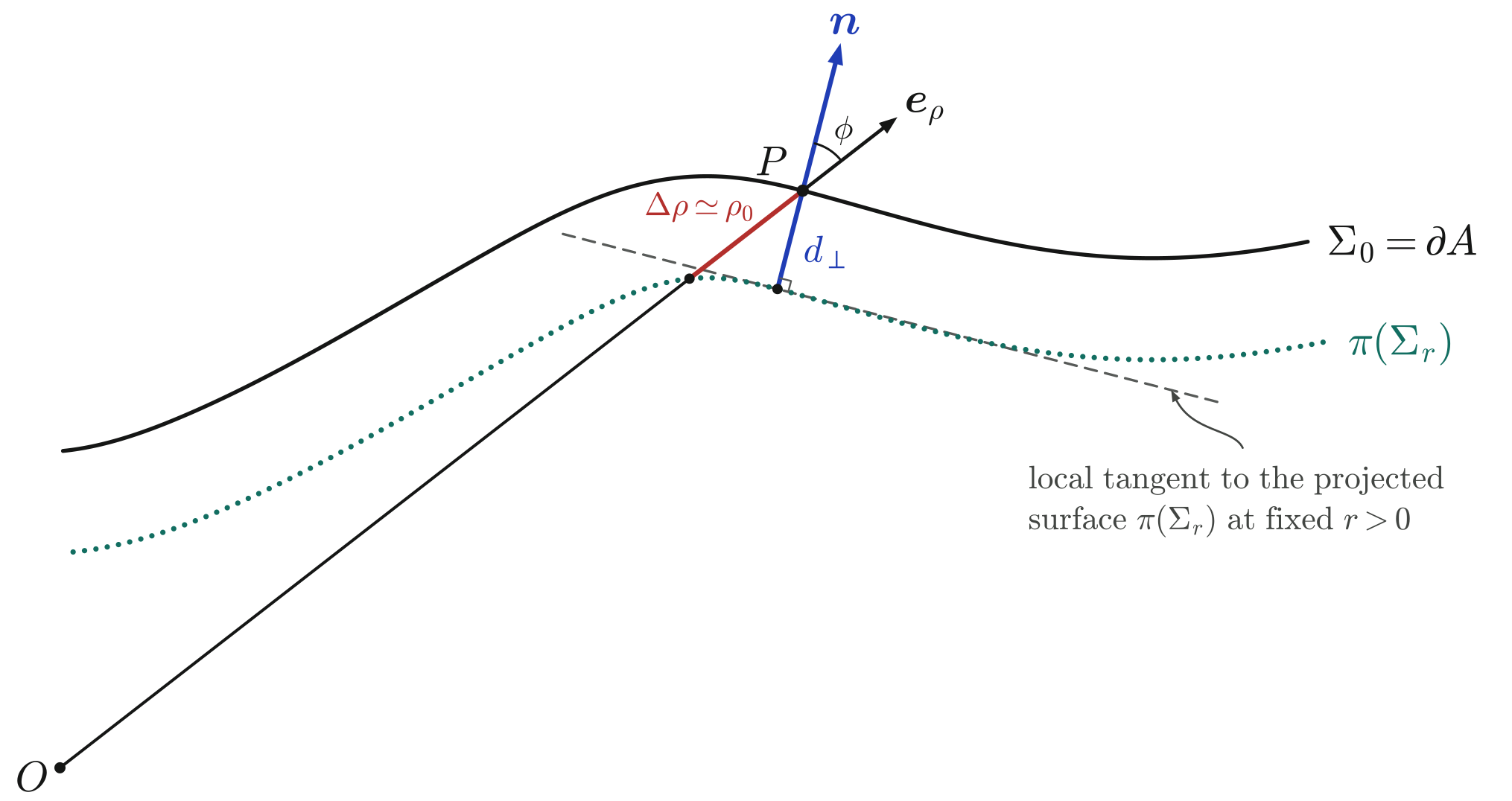}
	\caption{
    Spatial projection of the extremal-surface deformation on the boundary, with the holographic direction $r$ suppressed. The solid black curve represents the entangling boundary $\Sigma=\Sigma_0=\partial A$ of the region $A$ on the boundary spatial slice at $r=0$. The dotted green curve $\pi(\Sigma_r)$ is obtained by projecting the section $\Sigma_r$ of the bulk extremal surface at fixed $r>0$ onto this slice while keeping the radial and angular coordinates $(\rho,\Omega)$ about the origin $O$ fixed. At $P\in\Sigma_0$, the radial unit vector $\bm e_{\rho}$ along the ray from $O$ makes an angle $\phi$ with the outward unit normal $\bm n$ to $\Sigma_0$.  The red segment follows this ray inward from $P$ to $\pi(\Sigma_r)$ and has length $\approx -\rho_0$. The blue segment follows the normal $\bm n$ and has length $d_\perp=-\rho_0\cos\phi$ to leading order.
	}
	\label{fig:general_radial_vs_normal}
\end{figure}

The geometrical origin of the angular prefactor in \cref{general_rho0_factorized} can be understood by comparing the radial displacement from the entangling boundary $\Sigma=\partial A$ to the corresponding inward normal distance. To describe this deformation, let $\Sigma_r$ denote the section of the bulk extremal surface at a given holographic coordinate $r>0$. We denote the projection of this section by $\pi(\Sigma_r)$ onto the constant-time slice of the asymptotic boundary at $r=0$, while keeping the spatial coordinates $(\rho,\Omega)$ unchanged. In \cref{fig:general_radial_vs_normal}, the solid black curve represents the entangling boundary $\Sigma_0=\Sigma=\partial A$ of the subsystem $A$, while the dotted green curve represents the projected section $\pi(\Sigma_r)$. The point $P$ lies on $\partial A$ and indicates where we compare the radial direction with the outward normal to the entangling boundary. To determine the outward normal at this point, we first define
\be
 F(\rho,\Omega) = \rho - R \rho_\ell(\Omega) 
\ee
so that the boundary is found at $F=0$. Therefore, the normal vector is given by the gradient of $F$ at this surface. In spherical coordinates, 
\be
 \nabla F = \bm e_\rho -\frac{R}{\rho}\nabla_{\!\Omega} \rho_\ell
\ee
where $\nabla_{\!\Omega} $ denotes the angular part of the operator, i.e.,   the gradient with respect to the metric $\gamma_{ij}$ on the unit $(d-2)$-sphere. Evaluating the gradient at the surface gives the desired normal vector
\begin{align}
	\bm N
	\equiv  \nabla F|_{\rho=R\rho_\ell} =
	\bm e_{\rho}
	-
	{\bm\nabla_{\!\Omega}\rho_{\ell}\over\rho_{\ell}}~.
	\label{general_unnormalized_normal}
\end{align}
The norm of this vector is given by
\begin{align}
	|\bm N|^2
	=
	1+
	{\left(\partial_{\Omega}\rho_{\ell}\right)^2\over
		\rho_{\ell}^{\,2}}
	=
	{\cal W}^2~,
	\label{general_normal_norm}
\end{align}
so that the outward-pointing unit normal to the boundary entangling surface is described by $\bm n=\bm N/{\cal W}$.

Let $\phi$ be the angle between the radial direction $\bm e_{\rho}$ and the unit normal $\bm n$. Their inner product then leads to
\begin{align}
	\cos\phi
	=
	\bm e_{\rho}\cdot\bm n
	=
	{1\over{\cal W}}~,
	\label{general_cos_phi}
\end{align}
so that
\begin{align}
		{\cal W}(\Omega)
		=
		\sqrt{
			1+
			{\left(\partial_{\Omega}\rho_{\ell}\right)^2\over
				\rho_{\ell}^{\,2}}
		}
		=
		\sec\phi = \frac{1}{\cos\phi}~.
	\label{general_W_sec_phi}
\end{align}
The angular prefactor appearing in \cref{general_rho0_factorized} therefore has a simple geometrical interpretation as the relation between a displacement measured along the radial direction and its projection normal to the boundary entangling surface (see \cref{fig:general_radial_vs_normal}). With the embedding profile introduced in \cref{general_shape_large_R}, an inward deformation corresponds to $\rho_0(r,\Omega)<0$, and its projection along the local normal is therefore
\begin{align}
	\rho_0(r,\Omega)\cos\phi
	=
	\rho_0^{(S)}(r)~,
	\label{general_normal_component}
\end{align}
while the associated inward normal distance is described by
\begin{align}
	d_{\perp}(r,\Omega)
	=
	-\rho_0(r,\Omega)\cos\phi
	=
	-\rho_0^{(S)}(r)~.
	\label{general_normal_distance}
\end{align}

For an arbitrary smooth boundary entangling region the radial displacement differs from its normal projection because the chosen radial direction need not coincide with the local normal, as illustrated in \cref{fig:general_radial_vs_normal}. The factor ${\cal W}=\sec\phi$ precisely accounts for this difference. However, note that the above computation of the normal vector $\bm N$ and the factor ${\cal W}$ only used the geometry at the boundary, while the expressions described in \cref{general_normal_component,general_rho0_factorized} contain the same angle at nonzero $r$. This reflects the fact that while the projected surface $\pi(\Sigma_r)$ moves away from $\Sigma$ with increasing $r$, the two surfaces remain aligned  (to leading order in $1/R$). Additional local geometric information enters only at higher orders in $1/R$.

These geometrical observations also explain one potentially puzzling aspect of our results. Namely, we did not have any procedure to fix the location of the origin of the coordinate system with respect to the subregion $A$. Therefore, expressions such as \cref{general_rho0_solution}, should be independent of the choice of the origin, and this is not immediately obvious from the expression. However, we find that the shape of the leading order embedding $\rho$ is nontrivial only close to the boundary  $\Sigma$, and the geometrical interpretation shows that the shape of the embedding is a function of the distance from the boundary. Therefore the embedding and its area are determined locally at the boundary, which implies, in particular, that the result is independent of the choice of the origin.

This observation also allows us to relax the assumption that $A$ is star-shaped, since each sufficiently small patch of $\partial A$ admits a single-valued radial profile for a suitable choice of the polar origin. As follows from \cref{general_normal_distance}, the inward normal displacement is independent of this choice and remains finite at fixed $d$ and $r<r_h$ as $R/r_h\to\infty$. Since the principal curvatures of $\partial A$ scale as $1/R$, the area element of $\pi(\Sigma_r)$ agrees with that of $\partial A$ up to relative corrections of order $|\rho_0^{(S)}(r)|/R$. Consequently, each patch contributes the same radial integrand per unit boundary area as a wide strip at leading order.
	
The above analysis therefore also suggests that the shape independence of the boundary-area term in the large-region expansion of the HEE extends to arbitrary smooth entangling regions. In the following subsection, we will check this explicitly. We then go on
evaluating this common coefficient at large $d$ and establish the validity of \cref{eq:SElargeAintro} for arbitrary smooth entangling regions at leading order in $1/d$.

\subsection{The area coefficient}
At leading order in the large-region expansion, the normal displacement obtained in \cref{general_normal_distance} reduces the local area functional near each smooth boundary patch to the corresponding strip problem. Following in part the construction reviewed in \cref{review}, we can therefore extend the expansion of the entanglement entropy to general smooth subregions.

We work at fixed blackening factor $f(r)$ and consider uniformly scaled smooth regions $A$ whose curvature radii are of order $R$. We first take $R/r_h\to\infty$ at fixed $d$. A subsequent expansion at large $d$ will be considered in the next subsection. The renormalized entanglement entropy is defined by subtracting the local UV divergences without adding finite counterterms.

The result of the previous subsection can be written as
\begin{align}
 \rho_0(r,\Omega)=-{\cal W}(\Omega)\,u(r)~,
 \qquad
 u(0)=0~,
 \label{general_large_d_normal_displacement}
\end{align}
where $u \equiv d_\perp$ is the inward normal displacement which, as shown in \cref{general_normal_distance}, depends only on the holographic coordinate. Using \cref{general_spherical_profile,general_normal_distance} we obtain
\begin{align}
 u'(r)
 =
 \frac{(r/r_h)^{d-1}}
 {\sqrt{f(r)}
  \sqrt{1-(r/r_h)^{2d-2}}}~.
 \label{general_large_d_normal_profile}
\end{align}
The area element of the boundary entangling surface is
\begin{align}
 d\Sigma
 =
 R^{d-2}\rho_\ell^{\,d-2}
 \,{\cal W}(\Omega)\,
 d^{d-2}\Omega~.
 \label{general_large_d_boundary_measure}
\end{align}
Substituting
\cref{general_large_d_normal_displacement,general_large_d_boundary_measure}
into \cref{general_shape_leading_area} therefore gives
\begin{align}
 {\cal A}^{(0)}
 =
 \ell^{d-1}
 \int_{\partial A}d\Sigma
 \int \frac{dr}{r^{d-1}}
 \sqrt{\frac{1}{f(r)}+u'(r)^2}~.
 \label{general_large_d_local_area}
\end{align}
Thus the angular factor ${\cal W}$ is absorbed into the boundary area measure, and the remaining radial functional is precisely the strip functional per unit boundary area. This is the direct connection between the general-shape construction of the previous subsection and the strip analysis, whereas curvature effects enter at subleading orders in the large-region expansion.

The expansion leading to \cref{general_large_d_local_area} describes the outer part of the extremal surface and is not uniform in the immediate vicinity of the horizon. Consequently, substituting the leading-order expression given by \cref{general_large_d_normal_profile} into \cref{general_large_d_local_area} leads to a logarithmic divergence at the horizon. As in the strip calculation, in order to obtain a better-behaved expression, we extract the boundary-area contribution by subtracting the thermal volume term and comparing the surface with a rectangular approximation. The latter consists of a copy of $A$ at the horizon together with a radial cylinder extending $\partial A$ from the boundary to the horizon. Its area is
\begin{align}
 {\cal A}_{\rm rect}
 &=
 {\cal A}_{\rm hor}+{\cal A}_{\rm rad}~,
 \\
 {\cal A}_{\rm hor}
 &=
 \frac{\ell^{d-1}}{r_h^{d-1}}
 \operatorname{Vol}(A)~,
 \label{general_large_d_horizon_area}
 \\
 {\cal A}_{\rm rad}
 &=
 \ell^{d-1}\operatorname{Area}(\partial A)
 \int_\epsilon^{r_h}
 \frac{dr}{r^{d-1}\sqrt{f(r)}}~.
 \label{general_large_d_radial_area}
\end{align}
The first term gives $s\operatorname{Vol}(A)$ in the entropy, while the second factorizes because the boundary spatial embedding of the cylinder is independent of $r$.

At leading order in the large-region expansion, because $u$ measures distance perpendicular to $\partial A$, shifting a boundary element of area $d\Sigma$ inward by $du$ reduces the enclosed volume by $d\Sigma\,du$. The corresponding horizon area must therefore be subtracted when comparing the local extremal surface with the rectangular surface. This subtraction correctly accounts for the contribution from the volume term in \cref{general_large_d_horizon_area} at leading order in the $1/R$ expansion, provided that $u$ remains small compared to $R$. Using \cref{general_large_d_local_area}, we obtain
\begin{equation}
		\begin{aligned}
			\Delta\mathcal A^{\rm ren}
			&\equiv
			\mathcal A_{\rm exact}^{\rm ren}
			-\mathcal A_{\rm rect}^{\rm ren}
			\\
			&=\ell^{d-1}\operatorname{Area}(\partial A)
			\int_0^{r_h}dr\,
			\left[
			\frac{\sqrt{f(r)^{-1}+u'(r)^2}}{r^{d-1}}
			-\frac{u'(r)}{r_h^{d-1}}
			-\frac{1}{r^{d-1}\sqrt{f(r)}}
			\right]\\
			&\phantom{=}+4G_{D}\mathcal R_{d}(A)
			\\
			&=\ell^{d-1}\operatorname{Area}(\partial A)
			\int_0^{r_h}dr\,
			\frac{\sqrt{1-(r/r_h)^{2d-2}}-1}
			{r^{d-1}\sqrt{f(r)}}
			+4G_{D}\mathcal R_{d}(A)
			\\
			&\equiv \ell^{d-1}r_h^{2-d}
			\operatorname{Area}(\partial A)\,B_{d}
			+4G_{D}\mathcal R_{d}(A)~.
		\end{aligned}
	\label{general_large_d_area_difference}
\end{equation}
Here ${\cal R}_{d}(A)$ collects the curvature and finite-size corrections that are subleading in the large-region expansion
\begin{align}
 \frac{{\cal R}_{d}(A)}
 {s r_h\operatorname{Area}(\partial A)}
 \longrightarrow 0
 \qquad
 \text{as}\quad   R/r_h\to\infty
 \quad\text{at fixed }d~.
 \label{general_large_d_remainder}
\end{align}
That is, ${\cal R}_{d}(A)$ captures contributions from $\rho_1(r,\Omega)$ and higher order terms when the expansion is continued to higher orders as well as higher order terms arising from the curvature of $\partial A$ that are missed by approximating the  horizon area as the integral of $d\Sigma\,du$. The three terms in the first integral in \cref{general_large_d_area_difference} are to be combined with a common horizon cutoff before that cutoff is removed. Their combination is finite for non-extremal black holes, although the local extremal-surface and horizon-subtraction terms separately diverge at the horizon.

The superscripts in \cref{general_large_d_area_difference} indicate that the expressions entering here should be renormalized by subtracting the divergent terms at the UV boundary. The renormalization procedure depends on the near-boundary behavior of the blackening factor $f(r)$ which we have not yet specified. However, if we assume the standard asymptotics $f(r) = 1 +{\cal O}(r^{d}) $, the renormalization does not enter the area difference explicitly at leading order in $1/R$, as was the case for spherical subregions in \cref{sec_p_spherical}. The only divergence appearing here is the leading order divergence in $r$ which cancels between the first and last term in the square brackets in \cref{general_large_d_area_difference}.

Note that we still have not taken $d$ to be large. Before doing that, we make a simple observation on the subleading term in the large-region expansion of the HEE at fixed $d$ and for any subregion $A$. Namely, the area term in \cref{general_large_d_area_difference} depends on the spatial geometry only through $\operatorname{Area}(\partial A)$. The same holds, by construction for the area term in the rectangular approximation, $\mathcal{A}_{\rm rect}^{\rm ren}$, which arises from the cylinder connecting $\partial A$ to the horizon. Therefore, the whole area term only depends on $A$ through  $\operatorname{Area}(\partial A)$. Combining \cref{general_large_d_area_difference} with the expressions of the area of the straight piece, already analyzed in \cref{wide_strip}, we obtain for the HEE
\begin{align} \label{eq:SEE_large_R_fixed_d}
  S_\mathrm{EE}^\mathrm{ren}(A) &= s \operatorname{Vol}(A)
    + s\, r_h\, b_d \operatorname{Area}(\partial A) + \mathcal{R}_d(A) \ , \\
  b_d &\equiv r_h^{d-2}\int_0^{r_h}\frac{dr}{r^{d-1}}
    \left(\frac{\sqrt{1-(r/r_h)^{2d-2}}}{\sqrt{f(r)}}-1\right)
    -\frac{1}{d-2} \ , \nonumber
\end{align}
at any fixed $d>2$, where the thermal entropy density $s$ is given in \cref{eq:Tsdefs}, and $\mathcal{R}_d(A)$ is again subleading in the large-region expansion. Note that the coefficient $b_d$ on the second line of \cref{eq:SEE_large_R_fixed_d} takes the same form as found for the strip and the sphere in \cite{Gushterov:2017vnr}.

\subsection{Application to charged black holes at large $d$}
\label{sec_general_large_d}
We now apply the construction developed in the previous subsection to planar charged AdS$_{d+1}$ black holes and determine the leading boundary-area coefficient at large $d$. 

The background metric is given by setting (see, e.g., \cite{Gursoy:2021vpu,Jain:2025xko})
\begin{align}
g(r) &= f(r) = f_q(r)~,
 \label{general_large_d_metric}
 \\
 f_q(r)
 &=
 1-\left(1+\frac{dq}{d-2}\right)
 \left(\frac{r}{r_h}\right)^d
 +\frac{dq}{d-2}
 \left(\frac{r}{r_h}\right)^{2d-2}~,
 \label{general_large_d_charged_blackening}
\end{align}
in the general metric described in \cref{general_BH_metric}. Here $q$ is a dimensionless squared charge, with $q=0$ corresponding to the neutral black hole and $q=1$ to extremality. With this normalization, the temperature, thermal entropy density, chemical potential, and charge density are
\begin{align}
 T&=\frac{d(1-q)}{4\pi r_h}~,
 &\qquad
 s&=\frac{\ell^{d-1}}{4G_{D}r_h^{d-1}}~,& \nonumber\\ 
 \mu &= \frac{\sqrt{2d(d-1)}\ell}{(d-2)r_h}\sqrt{q}~, \qquad & Q &= \frac{1}{16\pi G_{D}}\frac{\sqrt{2d(d-1)}\ell^{d-2}}{r_h^{d-1}}\sqrt{q}~,
 \label{general_large_d_thermo}
\end{align}
respectively.

At this point, we could simply insert the blackening factor in the integral $b_d$ in \cref{eq:SEE_large_R_fixed_d} and evaluate the result. However, in order to better understand how the result arises, we first take a step back to the area difference in \cref{general_large_d_area_difference}, following the logic of the examples presented in \cref{review}.

We first show that the area difference between the extremal surface and its rectangular approximation is subleading at large $d$. To make the large-$d$ counting explicit, define
\begin{align}
 w=\left(\frac{r}{r_h}\right)^d~,
 \qquad
 m_{d,q}=1+\frac{dq}{d-2}~,
 \qquad
 \widehat f_{d,q}(w)
 =
 1-m_{d,q}w+(m_{d,q}-1)w^{2-2/d}~,
 \label{general_large_d_w_def}
\end{align}
where $m_{d,q}$ is a dimensionless parameter proportional to the mass density of the charged black hole at fixed $r_h$. Then \cref{general_large_d_area_difference} becomes
\begin{align}
 \Delta{\cal A}^{\rm ren}
 &=
 \ell^{d-1}r_h^{2-d}
 \operatorname{Area}(\partial A)\,B_{d,q}
 +4G_{D}{\cal R}_{d}(A)~,
 \\
 B_{d,q}
 &\equiv
 \frac{1}{d}\int_0^1dw\,
 w^{-2+2/d}
 \frac{\sqrt{1-w^{2-2/d}}-1}
 {\sqrt{\widehat f_{d,q}(w)}}~.
 \label{general_large_d_bending_correction}
\end{align}
This is the same bending correction as in the charged strip
calculation of \cite{Jain:2025xko}. At fixed $q<1$,
\begin{align}
 \widehat f_{d,q}(w)
 \longrightarrow
 (1-w)(1-qw)~,
 \qquad (d\to\infty)~.
\end{align}
The integral defining $B_{d,q}$ is finite, as one may check by expanding the integrand both at the AdS boundary and at the black hole horizon. Therefore $B_{d,q}={\cal O}(1/d)$. We conclude that the rectangular approximation reproduces the leading large-$d$ boundary-area contribution for general smooth regions.

As in the strip calculation \cite{Jain:2025xko}, reviewed in \cref{wide_strip}, the remaining technical step is to evaluate the area of the radial cylinder in \cref{general_large_d_radial_area}. To this end, we define the corresponding renormalized radial integral as
\begin{align}
 I_{\rm rad}^{\rm ren}
 =
 \lim_{\epsilon\to0}
 \left[
 \int_\epsilon^{r_h}
 \frac{dr}{r^{d-1}\sqrt{f_q(r)}}
 -
 \frac{1}{(d-2)\epsilon^{d-2}}
 \right]~.
 \label{general_large_d_radial_ren}
\end{align}
Following \cref{eq:stAreareg2} and the charged calculation of \cite{Jain:2025xko}, we isolate the constant and linear terms in the small-$w$ expansion
\begin{align}
 I_{\rm rad}^{\rm ren}
 =
 r_h^{2-d}
 \left\{
 \frac{m_{d,q}}{4}
 -
 \frac{1}{d-2}
 +
 \frac{1}{d}\int_0^1dw\,w^{-2+2/d}
 \left[
 \frac{1}{\sqrt{\widehat f_{d,q}(w)}}
 -1-\frac{m_{d,q}}{2}w
 \right]
 \right\}~.
 \label{general_large_d_radial_subtracted}
\end{align}
For fixed $q<1$, the subtracted integral has a finite large-$d$ limit. The leading contribution instead comes from the linear term, whose integral compensates the explicit factor of $1/d$,
\begin{align}
 \frac{1}{d}\int_0^1dw\,
 w^{-2+2/d}\,\frac{m_{d,q}}{2}\,w
 =
 \frac{m_{d,q}}{4}~,
\end{align}
already included as the first term in \cref{general_large_d_radial_subtracted}. Consequently, inserting the expression for the mass parameter $m_{d,q}$ from \cref{general_large_d_w_def} 
\begin{align}
 I_{\rm rad}^{\rm ren}
 =
 r_h^{2-d}
 \left[
 \frac{1+q}{4}
 +{\cal O}\!\left(\frac{1}{d}\right)
 \right]~.
 \label{general_large_d_radial_integral_result}
\end{align}

Finally, combining the horizon and radial-cylinder contributions given by \cref{general_large_d_horizon_area,general_large_d_radial_area}, using the renormalized radial integral in \cref{general_large_d_radial_integral_result}, and including the area difference in \cref{general_large_d_area_difference}, we obtain\footnote{As we remarked above, we may alternatively use the expression \cref{eq:SEE_large_R_fixed_d} to obtain \cref{general_large_d_entropy_unreduced} directly. Doing so, one may lift the assumption that the black hole is not extremal, as \cref{eq:SEE_large_R_fixed_d} remains well defined also when $q \to 1$.} the renormalized entanglement entropy as
\begin{align}
 S_{\rm EE}^{\rm ren}(A)
 ={}&
 s\operatorname{Vol}(A)
 +
 s r_h
 \left[
 \frac{1+q}{4}
 +{\cal O}\!\left(\frac{1}{d}\right)
 \right]
 \operatorname{Area}(\partial A)
 +
 {\cal R}_{d}(A)~,
 \label{general_large_d_entropy_unreduced}
\end{align}
where we used the expression for entropy density from \cref{general_large_d_thermo}. The leading boundary-area coefficient therefore agrees with the charged strip result and it is independent of the local shape of $\partial A$, while the neutral result \cite{Jain:2025xko} is recovered by setting $q=0$. Inserting here the rest of the thermodynamic variables from \cref{general_large_d_thermo}, we reproduce \cref{eq:SElargeAintro}. The analysis for general smooth regions establishes the local strip functional and the corresponding horizon subtraction, allowing the remaining radial integrals to be evaluated following the strip calculation.

\section{Discussion}\label{sec_discussion}
In this work, we studied how the curvature of the entangling boundary affects the leading finite correction to the thermal volume term in the renormalized HEE at high temperature. The wide-strip analysis of \cite{Jain:2025xko} showed that this correction is proportional to the area of the entangling boundary and related its coefficient to equilibrium thermodynamic quantities in the limit of large boundary spacetime dimension $d$, as expressed in \cref{eq:SElargeAintro}. Moreover, the agreement between the boundary-area coefficients for a wide strip and a large sphere in the same black brane background holds already at fixed $d$ \cite{Gushterov:2017vnr}. To understand the origin of this agreement, we considered generalized $p$-spherical regions in the neutral planar AdS black hole background, allowing us to vary the number $p$ of curved directions of the entangling boundary. Since the first curvature-dependent term in the large-$R$ expansion of the embedding equation is proportional to $p/R$, the leading displacement $\rho_0(r)$ coincides with the wide-strip profile throughout the family, including $p=d-2$, the complete spherical case.

Interestingly, as it turns out, this observation applies to much more general cases: the wide-strip profile governs the inward bending of the extremal surface even for an entangling region $A$ whose curvature varies along its smooth boundary. To characterize this bending at a given bulk radius $r$, we projected the corresponding cross section of the extremal surface onto the boundary spatial slice at $r=0$, keeping its spatial coordinates fixed, and measured the distance from each point of $\partial A$ to the projected section along the local inward normal. When $A$ is uniformly enlarged at fixed $d$, the leading normal displacement at each bulk radius is independent of position along $\partial A$ and agrees with that of a wide strip in the same background. After subtraction of the horizon contribution, this common profile gives a finite term proportional to $\operatorname{Area}(\partial A)$ with the same coefficient as for a wide strip, while dependence on the local curvature of $\partial A$ enters only at higher orders in the large-region expansion.

The distinction between the large-region and large-$d$ limits is particularly important for a spherical entangling region. At fixed $d$, the sum of the principal curvatures of the entangling boundary is $(d-2)/R$, which determines the leading curvature-dependent term in the embedding equation and is suppressed in the large-region limit. If $d$ is also taken to be large, however, the number of curved directions grows, and the extent to which curvature corrections remain suppressed can depend on how they scale with $d$. We therefore take the large-region limit at fixed $d$ to isolate the coefficient of the finite boundary-area term, which agrees with the wide-strip coefficient for all the smooth regions considered here. It is the subsequent large-$d$ expansion of this common coefficient that yields the thermodynamic relation in \cref{eq:SElargeAintro} at leading order.

The bulk origin of this thermodynamic relation, for charged planar AdS black holes, including the neutral limit $q=0$, can be seen by extending the entangling boundary along the radial direction and closing the resulting cylinder with a copy of the entangling region on the horizon. The horizon patch accounts for the thermal volume term, while the renormalized area of the cylinder reproduces the finite boundary-area term up to a relative correction of order $1/d$ from the bending of the extremal surface at fixed $0\leq q<1$. At large $d$, the mass term in the blackening function controls the renormalized area of the radial cylinder. Since the same mass parameter determines the enthalpy density $sT+\mu Q$ in the boundary theory, the finite entropy per unit boundary area is proportional to this thermodynamic combination, with the factor of $r_h^2$ in \cref{eq:SElargeAintro} arising from the radial integration. At extremality ($q=1$), the radial-cylinder contribution and the bending correction each diverge logarithmically at the horizon, although their sum remains integrable there. Evaluating the two contributions together would therefore provide a starting point for extending the extremal strip analysis of \cite{Jain:2025xko} to large regions with smooth entangling boundaries.

Having identified the leading boundary-area term for nonextremal black holes, we examined how curvature enters the subtracted area density at the next order in the large-region expansion in the neutral background. As shown in \cref{app_p_spherical}, the first curvature-dependent correction to the embedding for generalized $p$-spherical regions is $\rho_1(r)/R$. The discussion in this appendix also showed that the leading UV divergence cancels in the area difference, while curvature-dependent UV divergences can arise only at relative order $1/R^2$ or higher. For the complete spherical case, we determined $\rho_1'(r)$ in \cref{rho1_correction} by imposing regularity at the turning point. When the subtracted area density is expanded to relative order $1/R$, the terms proportional to $\rho_1'(r)$ cancel by virtue of the equation of motion for the leading profile. The contribution that survives at this order has a geometric origin. At a given bulk radius $r$, the inward displacement $\rho_0(r)$ reduces the radius of the spherical cross section from $R$ to $R+\rho_0(r)$ at leading order, and the resulting fractional change in its area accounts for the entire correction to the subtracted area density at this order.

Our general analysis in \cref{sec:general} contained various simplifying assumptions. First, we assumed that the subregion $A$ is star-shaped. However, because our analysis shows that the subleading area term in \cref{eq:SElargeAintro} is determined locally near the boundary of $A$, it is clear that generalization to regions that are not star-shaped or have several components is straightforward. Second, we assumed that $A$ is bounded. However, again due to the fact that the area term is determined locally, and because most of the simple examples considered in \cref{review} are unbounded, it is expected that \cref{eq:SElargeAintro} continues to hold for generic unbounded regions $A$. Third, we assumed that the boundary of $A$ is smooth. This third assumption may also be partially lifted: if the boundary contains non-differentiable defects, which have lower dimension than $\partial A$, their contributions will be suppressed when taking the large-$R$ limit in \cref{sec:general}. Therefore, all these assumptions are mostly technical simplifications rather than real limitations of our results, but dealing with them rigorously is beyond the scope of this article.

It would be interesting to extend our analysis to large black holes in global AdS and determine whether the planar boundary-area coefficient also governs the leading correction to the thermal volume term for a CFT on a spatial sphere at high temperature. A hemisphere would provide a natural test of how the curvature of the boundary geometry affects this coefficient, since its entangling surface is an equator with vanishing extrinsic curvature within the sphere. A related question arises in homogeneous but anisotropic thermal states, where one could test whether the coefficient of the finite boundary-area term depends on orientation by comparing wide strips whose widths are measured along or transverse to the axis of anisotropy. One could then ask whether the leading finite contribution for a large region with a smooth boundary is given by integrating the strip coefficient over the entangling surface according to its local orientation.

\section*{Acknowledgment}
We thank P. Jain, R. Meyer and M. Watanabe for helpful discussions. We also acknowledge the assistance of ChatGPT (OpenAI) in the preparation of the manuscript, including language editing. The work of MA is supported by the National Natural Science Foundation of China (NSFC) (Grant No. 12275166
and No. 12675074) and by the Shanghai Post-doctoral Excellence Program (No. 2026289).

\appendix

\section{Large-$R$ expansion for generalized $p$-spherical regions}
\label{app_p_spherical}
In this appendix we present the equations for the leading embedding profile $\rho_0(r)$ and the first curvature correction $\rho_1(r)/R$ in the large-$R$ expansion given in \cref{rho_large_R_2}. We then discuss how the curvature of the entangling boundary affects the UV behavior of the area difference defined in \cref{DeltaA_p_def,DeltaAtilde_p}.

\subsection{Expansion of the embedding equation}
\label{app_p_embedding}
For the constant-time embedding $\rho=\rho(r)$ in the geometry described by \cref{bulk_metric_arbitrary_dim}, the induced metric on the extremal surface is
\begin{align}
	ds^2_{\rm ind}
	=
	{\ell^2\over r^2}
	\left[
	\left(
	{1\over f(r)}
	+
	\rho'(r)^{2}
	\right)dr^2
	+
	\rho(r)^2 d\Omega_p^2
	+
	d\vec y^{\,2}_{d-p-2}
	\right]~.
\end{align}
The corresponding area functional is given in \cref{area_func_p}, and varying it with respect to $\rho(r)$ yields the Euler-Lagrange equation of motion as
\begin{align}
	\partial_r
	\left[
	{\rho(r)^p\rho'(r)\over
		r^{d-1}
		{\cal H}(r)}
	\right]
	-
	{p\,\rho(r)^{p-1}\over r^{d-1}}
	{\cal H}(r)
	=0~,
	\label{EL_eom_p}
\end{align}
where
\begin{align}
	{\cal H}(r)
	\equiv
	\sqrt{
		{1\over f(r)}
		+
		\rho'(r)^{2}
	}~.\label{Hr}
\end{align}

At fixed $d$, one can consider the following large-$R$ expansion of the embedding profile
\begin{align}
	\rho(r)
	=
	R\,\rho_{-1}(r)
	+
	\rho_0(r)
	+
	{1\over R}\,\rho_1(r)
	+
	\cdots~.
	\label{rho_large_R_p}
\end{align}
Substituting \cref{rho_large_R_p} into \cref{area_func_p}, one finds that for a nonvanishing $\rho_{-1}'(r)$ away from the horizon, the leading contribution to the area functional, 
\begin{equation}
{\cal A}_p \propto R^{p+1}\allowbreak\int dr\,r^{1-d} \rho_{-1}(r)^p |\rho_{-1}'(r)|~.
\end{equation}
Minimization of the area functional at leading order of large-$R$ then requires $\rho_{-1}'(r)=0$ at fixed $r<r_h$, so that the leading embedding profile is constant. Imposing the boundary condition $\rho(0)=R$, one obtains $\rho_{-1}(r)=1$, and hence the embedding profile in \cref{rho_large_R_p} takes the form given in \cref{rho_large_R_2}.

Using the identity 
\begin{equation}
\mathcal H^2-\rho'^2=\frac{1}{f}    
\end{equation}
from \cref{Hr}, we rewrite \cref{EL_eom_p} in the form
\begin{align}
	{\cal E}_p[\rho]
	\equiv 
    \partial_r
	\left[
	{\rho'(r)\over r^{d-1}
	{\cal H}(r)}
	\right]
	-
	{p\over \rho(r)}
	{1\over r^{d-1}f(r){\cal H}(r)}
	=0~.
	\label{EL_eom_p_H_reduced_app}
\end{align}
which matches with \cref{EL_eom_p_H_reduced}. Since $p=0$ corresponds to the strip, one can isolate the explicit dependence of the embedding equation on $p$ by writing
\begin{align}
	{\cal E}_p[\rho]
	=
	{\cal E}_0[\rho]
	-
	{p\over \rho(r)}
	{1\over r^{d-1}f(r){\cal H}(r)}~.
	\label{Ep_vs_Esphere}
\end{align}
To determine the order at which curvature enters the equation, we use
\cref{rho_large_R_2} to write
\begin{align}
	{1\over \rho(r)}
	=
	{1\over R}
	+
	{\cal O}\left({1\over R^2}\right)~,
	\qquad
	{\cal H}(r)
	=
	{\cal H}_0(r)
	+
	{\cal O}\left({1\over R}\right)~,
\end{align}
with
\begin{align}
	{\cal H}_0(r)
	=
	\sqrt{
		{1\over f(r)}
		+
		\rho_0'(r)^{2}
	}~.
\end{align}
The second term in \cref{Ep_vs_Esphere} therefore behaves as
\begin{align}
	{p\over \rho(r)}
	{1\over r^{d-1}f(r){\cal H}(r)}
	=
	{p\over R}
	{1\over r^{d-1}f(r){\cal H}_0(r)}
	+
	{\cal O}\!\left({1\over R^2}\right)~.\label{EL_pspherical_second_term}
\end{align}
Expanding the complete expression in \cref{Ep_vs_Esphere} through order $1/R$ then gives
\begin{align}
	{\cal E}_p[\rho]
	={}&
	{\cal E}_0[\rho_0]
	+
	\frac{1}{R}
	\left\{
	\partial_r
	\left[
	\frac{\rho_1'(r)}{r^{d-1}f(r){\cal H}_0(r)^3}
	\right]
	-\frac{p}{r^{d-1}f(r){\cal H}_0(r)}
	\right\}
	+{\cal O}\!\left(\frac{1}{R^2}\right)~.
	\label{Ep_largeR_expansion}
\end{align}
The leading nontrivial equation is independent of $p$ and coincides with the strip equation,
\begin{align}
	\partial_r
	\left[
	\frac{\rho_0'(r)}{r^{d-1}{\cal H}_0(r)}
	\right]
	=0~.
	\label{rho0_equation_p}
\end{align}
Solving for $\rho_0'(r)$ and choosing the inward branch, one obtains
\begin{align}
	\rho_0'(r)
	=
	-\frac{(r/r_0)^{d-1}}
	{\sqrt{f(r)}
		\sqrt{1-(r/r_0)^{2d-2}}}~.
	\label{rho0_prime_general}
\end{align}
Considering the large-region limit $r_0\to r_h$ at fixed $r<r_h$ and integrating the above expression with the boundary condition $\rho_0(0)=0$, we obtain the leading embedding profile given in \cref{rho0_solution_p}.

At the next order, setting the coefficient of $1/R$ in \cref{Ep_largeR_expansion} to zero yields
\begin{align}
	\partial_r
	\left[
	\frac{\rho_1'(r)}{r^{d-1}f(r){\cal H}_0(r)^3}
	\right]
	=
	\frac{p}{r^{d-1}f(r){\cal H}_0(r)}~.
	\label{Espherical_R}
\end{align}
For $p=d-2$, \cref{Espherical_R} reduces to the equation governing the first curvature correction to the spherical embedding. We discuss its solution and examine the behavior of both $\rho_1(r)$ and the subtracted area density near the asymptotic boundary and the horizon in \cref{rho1_correction}.

\subsection{UV behavior of the area difference}
\label{app_p_area}
There is a subtlety in extending the subtraction procedure for the strip to generalized $p$-spherical regions that is worth discussing. Namely, in the case of the strip ($p=0$), the UV divergences cancel completely between the first and last terms in \cref{DeltaAtilde_p}, whereas for $p>0$, the curvature of the entangling boundary can give rise to additional UV divergences. Using the equation of motion in \cref{EL_eom_p}, the UV expansion of the first term in \cref{DeltaAtilde_p} then becomes
\begin{equation} \label{UV_div_general}
	{\rho(r)^p\over r^{d-1}}
	\sqrt{{1\over f(r)}+\rho'(r)^2}
	=
	\frac{R^p}{r^d}
	\left[
	r-\frac{p^2(d-3)}{2(d-2)^2}\frac{r^3}{R^2}
	+{\cal O}\left(\frac{r^5}{R^4}\right)
	+{\cal O}\left(\frac{r^{d+1}}{r_h^d}\right)
	\right]~,
\end{equation}
where the leading term in the square brackets cancels against the leading contribution from the last term in \cref{DeltaAtilde_p}. The subleading terms in $r$, however, can also give rise to UV divergences. Since these divergences can arise only at relative order $1/R^2$ or higher, they do not affect the analysis discussed in \cref{sec_p_spherical}. They should, however, be subtracted when extending the analysis to higher orders in the large-$R$ expansion. For the complete spherical case ($p=d-2$), we encounter this curvature-dependent divergence explicitly at relative order $1/R^2$ in \cref{rho1_correction}.

\section{On higher-order contributions near the boundary and near the horizon}\label{rho1_correction}
In \cref{sec_p_spherical}, we introduced the large-$R$ expansion for a generalized $p$-spherical entangling region and showed that the choice $p=d-2$ corresponds to the complete spherical subregion. For this case, the extremal-surface profile takes the form given in \cref{rho_large_R_2},
\begin{align}
	\rho(r)
	=
	R
	+
	\rho_0(r)
	+
	{1\over R}\rho_1(r)
	+
	{\cal O}\!\left({1\over R^2}\right)~.
	\label{rho1}
\end{align}
In this appendix, we analyze the first curvature-dependent correction $\rho_1(r)$ to the complete spherical embedding in the neutral planar AdS black hole background (see also \cite{Liu:2013una}). In particular, we determine the regular solution for $\rho_1'(r)$ and study its behavior near the asymptotic boundary, at the turning point, and in the near-horizon limit. We then examine its contribution to the subtracted area density, identifying the UV divergence at relative order $1/R^2$ for $d\geq 4$ and verifying that the near-horizon contributions remain integrable.

Substituting $p=d-2$ and the low-order solution \cref{rho0_prime_general} in \cref{Espherical_R}  gives a linear equation for $\rho_1'(r)$,
\begin{align}
	{\cal P}(r) \rho_1''(r)+{\cal Q}(r) \rho_1'(r)+{\cal S}(r)=0 ~,
	\label{rho1_diff_eq}
\end{align}
where the coefficient functions are defined as
\begin{align}
	{\cal P}(r)
	&=2 r\left(r_ 0^2 r^{2 d} - r^2 r_ 0^{2 d}\right)\left(r^d - r_h^d \right)~,
	\label{rho1_P_app}
	\\
	{\cal Q}(r)
	&=
	(d - 2) r^{d + 2} r_ 0^{2 d} - 
	4 (d - 1) r_ 0^2 r^{2 d} r_h^d + (5 d - 4) r_ 0^2 r^{3 d} - 
	2 (d - 1) r^2 r_ 0^{2 d} r_h^d~,
	\label{rho1_Q_app}
	\\
	{\cal S}(r)
	&=
	-2 (d - 2) r^3 r_ 0^{2 d} r_h^d~.
	\label{rho1_S_app}
\end{align}
Thus, once the turning point $r_0$ is fixed by the lower-order solution, the equation for $\rho_1(r)$ is completely determined by the background geometry. In particular, no additional lower-order integration constant appears in \cref{rho1_diff_eq}.

Note that \cref{rho1_diff_eq} is linear in $\rho_1'(r)$, satisfying an inhomogeneous differential equation. Introducing the integrating factor
\begin{align}
    \mu(r)
    =
    \exp\left[\int^r dx\,{ {\cal Q}(x)\over {\cal P}(x)}\right]~,\label{mu}
\end{align}
the general solution for $\rho_1'(r)$ can be obtained in the standard form as
\begin{align}
    \rho_1'(r)
    =
    \mu(r)^{-1}
    \left[
    c_2-
    \int^r dK\,
    \mu(K){ {\cal S}(K)\over {\cal P}(K)}
    \right]~.
    \label{rho1_prime}
\end{align}
Here $c_2$ is an integration constant, which we fix by requiring $\rho_1'(r)$ to remain finite as $r\to r_0$ at fixed $r_0<r_h$ \footnote{The lower limit of the $K$-integration in \cref{rho1_prime} is arbitrary and can be absorbed into a redefinition of the integration constant $c_2$. Similarly, the lower limit of the integrating factor $\mu(r)$ described in \cref{mu} is arbitrary, since changing it rescales $\mu(r)$ by an overall constant, which can again be absorbed into a corresponding rescaling of $c_2$ in \cref{rho1_prime}, leaving $\rho_1'(r)$ unchanged.}.

Let us now focus on the asymptotic region to examine its behavior and check whether the $\rho_1(r)$ correction is consistent with the boundary anchoring of the extremal surface. Expanding near the conformal boundary $r\to 0$ one obtains,
\begin{align}
	\rho_1'(r)
	\simeq
	-r
	+{\cal O}\!\left(r^{d-1}\right)~,
	\qquad r\to 0~.
	\label{rho1_uv_prime}
\end{align}
Consequently,
\begin{align}
	\rho_1(r)
	\simeq
	-{r^2\over 2}
	+{\cal O}\!\left(r^d\right)~,
	\qquad r\to 0~.
	\label{rho1_uv}
\end{align}
This implies that the $\rho_1(r)$ correction is regular at the asymptotic boundary $r\to 0$ and is consistent with the boundary anchoring condition $\rho(0)=R$, provided we choose the additive integration constant of $\rho_1(r)$ such that $\rho_1(0)=0$. Thus, the higher-order correction $\rho_1(r)$ does not deform the embedding surface at the boundary. Instead, it only modifies the subleading bending of the surface as it extends toward the bulk interior.

We next determine the integration constant $c_2$ in \cref{rho1_prime} by requiring $\rho_1'(r)$ to remain finite as $r\to r_0$ for a fixed leading-order solution $\rho_0(r)$ specified by $r_0<r_h$ in \cref{rho0_prime_general}, before considering the large-region limit $r_0\to r_h$. Using the coefficient functions in \cref{rho1_P_app,rho1_Q_app,rho1_S_app} together with the definition in \cref{mu}, the inverse integrating factor and the integrand in \cref{rho1_prime} behave near $r=r_0$ as
\begin{align}
	\mu(r)^{-1}
	&\sim
	(r_0-r)^{-3/2}~,
	\nonumber\\
	\mu(r)\frac{\mathcal S(r)}{\mathcal P(r)}
	&\sim
	(r_0-r)^{1/2}~.
	\label{app_fixed_r0_behavior}
\end{align}
The integral in \cref{rho1_prime} therefore approaches a finite endpoint value at $r=r_0$ with a correction proportional to $(r_0-r)^{3/2}$, whereas a nonzero constant remaining inside the square brackets would produce $\rho_1'(r)\sim(r_0-r)^{-3/2}$ and consequently a divergent $\rho_1(r)$. Requiring $\rho_1'(r)$ to remain finite as $r\to r_0$ at fixed $r_0<r_h$ therefore fixes the integration constant as
\begin{align}
	c_2
	=
	\int^{r_0}dK\,
	\mu(K)\frac{\mathcal S(K)}{\mathcal P(K)}~,
	\label{app_integration_constant}
\end{align}
where the lower integration limit is the same as in \cref{rho1_prime}. Substituting this in \cref{rho1_prime}, the regular solution can consequently be written as
\begin{align}
	\rho_1'(r)
	=
	-\mu(r)^{-1}
	\int_{r_0}^{r} dK\,
	\mu(K){ {\cal S}(K)\over {\cal P}(K)}~.
	\label{app_regular_rho1_solution}
\end{align}
The $|r-r_0|^{3/2}$ behavior of the integral precisely compensates the $|r-r_0|^{-3/2}$ prefactor, leaving a regular turning-point limit of the solution $\rho_{1}(r)$.

Having fixed the integration constant $c_2$, we now consider the large-region limit $r_0\to r_h$ in \cref{app_regular_rho1_solution} at fixed $0<r<r_h$, and subsequently examine the resulting solution as $r\to r_h$. Thus, for the neutral background described in \cref{sec_p_spherical} with $p=d-2$, we obtain the near-horizon expansion of the solution as
\begin{align}
	\rho_1'(r)
	={}&
	\frac{(d-2)r_h^2}
	{2d(d-1)(r-r_h)}
	-
	\frac{(d-2)(9d-14)r_h}
	{16d(d-1)}
	\nonumber\\
	&+
	\frac{(d-2)(117d^2-304d+164)}
	{576d(d-1)}
	(r-r_h)
	+
	\mathcal O\!\left((r-r_h)^2\right)~.
	\label{app_rho1_horizon_expansion}
\end{align}
Integrating the above expansion for $\rho_1'(r)$ and the leading-order embedding determined by \cref{rho0_prime_general}, we obtain the following near-horizon profiles in terms of $\delta=1-r/r_h$,
\begin{align}
	\frac{\rho_0(r)}{r_h}
	&=
	\frac{1}{\sqrt{2d(d-1)}}\log\delta
	+\mathcal O(\delta^0)~,
	\nonumber\\
	\frac{\rho_1(r)}{r_h^2}
	&=
	\frac{d-2}{2d(d-1)}\log\delta
	+\mathcal O(\delta^0)~.
	\label{app_embedding_horizon_logarithms}
\end{align}
The above expressions show that both $\rho_0(r)$ and $\rho_1(r)$ diverge logarithmically near the horizon. In the following, we now examine how the embedding correction $\rho_1(r)$ modifies the near-boundary and near-horizon behavior of the subtracted area introduced in \cref{sec_p_spherical}.

For the complete spherical region $p=d-2$, the large-region expressions in \cref{DeltaA_p_def,DeltaAtilde_p} give
\begin{align}
	\Delta{\cal A}_{d-2}
	&=
	\ell^{d-1}\Omega_{d-2}
	\int_\epsilon^{r_h}dr\,
	\Delta\widetilde{\cal A}_{d-2}(r)~,
	\nonumber\\
	\Delta\widetilde{\cal A}_{d-2}(r)
	&=
	\rho(r)^{d-2}
	\left[
	\frac{{\cal H}(r)}{r^{d-1}}
	+
	\frac{\rho'(r)}{r_h^{d-1}}
	\right]
	-
	\frac{R^{d-2}}{r^{d-1}\sqrt{f(r)}}~,
	\label{app_area_difference}
\end{align}
where $\epsilon$ is a UV cutoff and ${\cal H}(r)$ is defined in \cref{Hr}. We first expand the square brackets in \cref{app_area_difference} at fixed $0<r<r_h$. Using \cref{rho1} and the definition of ${\cal H}(r)$, we obtain
\begin{align}
	\frac{{\cal H}(r)}{r^{d-1}}
	+
	\frac{\rho'(r)}{r_h^{d-1}}
	={}&
	\frac{{\cal H}_0(r)}{r^{d-1}}
	+
	\frac{\rho_0'(r)}{r_h^{d-1}}
	\nonumber\\
	&+
	\frac{\rho_1'(r)}{R}
	\left[
	\frac{\rho_0'(r)}
	{r^{d-1}{\cal H}_0(r)}
	+
	\frac{1}{r_h^{d-1}}
	\right]
	+
	{\cal O}\!\left(R^{-2}\right)~,
	\label{app_area_bracket_expansion}
\end{align}
where ${\cal H}_0$ is ${\cal H}$ evaluated on the leading order profile $\rho_0$.
The leading combination in this expression remains nonzero, while the coefficient multiplying $\rho_1'(r)/R$ vanishes in the large-region limit, since considering $r_0\to r_h$ in \cref{rho0_prime_general} provides
\begin{align}
	\frac{\rho_0'(r)}
	{r^{d-1}{\cal H}_0(r)}
	+
	\frac{1}{r_h^{d-1}}
	=
	0~.
	\label{app_area_linear_cancellation}
\end{align}
Therefore, to obtain the first nonzero contribution from $\rho_1'(r)$, we Taylor-expand the square brackets in \cref{app_area_difference} about $\rho'=\rho_0'(r)$ at fixed $r$ through order $1/R^2$, which contains
\begin{align}
	\left.
	\frac{\partial^2{\cal H}}{\partial\rho'^2}
	\right|_{\rho'=\rho_0'}
	&=
	\frac{1}{{\cal H}_0(r)}
	-
	\frac{\rho_0'(r)^2}{{\cal H}_0(r)^3}
	=
	\frac{1}{f(r){\cal H}_0(r)^3}~.
	\label{app_area_quadratic_coefficient}
\end{align}
Consequently, the expression in square brackets in \cref{app_area_difference} becomes
\begin{align}
	\frac{{\cal H}(r)}{r^{d-1}}
	+
	\frac{\rho'(r)}{r_h^{d-1}}
	={}&
	\frac{{\cal H}_0(r)}{r^{d-1}}
	+
	\frac{\rho_0'(r)}{r_h^{d-1}}
	\nonumber\\
	&+
	\frac{1}{R^2}
	\frac{\rho_1'(r)^2}
	{2r^{d-1}f(r){\cal H}_0(r)^3}
	+
	{\cal O}\!\left(R^{-3}\right)~,
	\label{app_area_bracket_quadratic}
\end{align}
where the term linear in the next-to-next-to-leading correction $\rho_2'(r)$ vanishes in the same way as the term linear in $\rho_1'(r)$ in \cref{app_area_bracket_expansion}.

We next include the embedding-dependent prefactor, whose expansion follows from \cref{rho1} as
\begin{align}
	\frac{\rho(r)^{d-2}}{R^{d-2}}
	=
	1
	+
	\frac{d-2}{R}\rho_0(r)
	+
	\frac{1}{R^2}
	\left[
	(d-2)\rho_1(r)
	+
	\frac{(d-2)(d-3)}{2}\rho_0(r)^2
	\right]
	+
	{\cal O}\!\left(R^{-3}\right)~.
	\label{app_area_prefactor}
\end{align}
Multiplying \cref{app_area_bracket_quadratic} by this prefactor, we obtain the large-$R$ expansion of the complete subtracted area-density in \cref{app_area_difference} as
\begin{align}
	\frac{\Delta\widetilde{\cal A}_{d-2}(r)}
	{R^{d-2}}
	=
	\Delta A_{d-2}(r)
	+
	\frac{\Delta A^{(1)}(r)}{R}
	+
	\frac{\Delta A^{(2)}(r)}{R^2}
	+
	{\cal O}\!\left(R^{-3}\right)~,
	\label{app_area_expansion}
\end{align}
where $\Delta A_{d-2}(r)$ is the leading reduced density defined in \cref{DeltaA_reduced_p}, and the subleading corrections are
\begin{align}
	\Delta A^{(1)}(r)
	&=
	(d-2)\rho_0(r)
	\left[
	\frac{{\cal H}_0(r)}{r^{d-1}}
	+
	\frac{\rho_0'(r)}{r_h^{d-1}}
	\right]~,
	\label{app_area_first_correction}\\
	\Delta A^{(2)}(r)
	&=
	\left[
	(d-2)\rho_1(r)
	+
	\frac{(d-2)(d-3)}{2}\rho_0(r)^2
	\right]
	\left[
	\frac{{\cal H}_0(r)}{r^{d-1}}
	+
	\frac{\rho_0'(r)}{r_h^{d-1}}
	\right]
	\nonumber\\
	&\quad+
	\frac{\rho_1'(r)^2}
	{2r^{d-1}f(r){\cal H}_0(r)^3}~.
	\label{app_area_second_correction}
\end{align}
Therefore, the order $1/R$ correction to the subtracted area density arises entirely from the $\rho_0(r)$ term in the prefactor, while $\rho_1(r)$ first enters at order $1/R^2$ through the expansions of both the prefactor and the term in square brackets in \cref{app_area_difference}.

Near the conformal boundary $r\to 0$, the leading solution in \cref{rho0_solution_p} behaves as $\rho_0(r)=-r^d/(d\, r_h^{d-1})+{\cal O}(r^{2d})$, which implies that at order $1/R$ the large-region correction in \cref{app_area_first_correction} gives
\begin{align}
	\Delta A^{(1)}(r)
	&=
	-\frac{d-2}{d\,r_h^{d-1}}\,r
	+
	{\cal O}\!\left(r^{d+1}\right)~,
	\label{app_area_boundary}
\end{align}
The leading contribution is therefore proportional to $r$ and vanishes at the conformal boundary. Hence the $\rho_1(r)$ correction does not introduce any additional UV divergence in the subtracted area density at order $1/R$.
At order $1/R^2$ we do encounter one divergent term,
\begin{equation}
    	\Delta A^{(2)}(r) = -\frac{d-3}{2}r^{3-d} + {\cal O}\!\left(r\right)~.
\end{equation}
However, this divergence matches exactly with the general expansion of \cref{UV_div_general}, where one should set $p=d-2$. It is therefore not a result of expanding in $1/R$, and will be cancelled by renormalization.

To examine the horizon behavior, we use \cref{rho0_prime_general} with $r_0=r_h$ to obtain
\begin{align}
	\frac{{\cal H}_0(r)}{r^{d-1}}
	+
	\frac{\rho_0'(r)}{r_h^{d-1}}
	&=
	\frac{\sqrt{1-(r/r_h)^{2d-2}}}
	{r^{d-1}\sqrt{f(r)}}
	\nonumber\\
	&=
	\frac{1}{r_h^{d-1}}
	\sqrt{\frac{2(d-1)}{d}}
	\left[1+{\cal O}(\delta)\right]~,
	\qquad
	\delta=1-\frac{r}{r_h}\to0~.
	\label{app_area_horizon_combination}
\end{align}
Substituting this into \cref{app_area_first_correction}, we obtain
\begin{align}
	\Delta A^{(1)}(r)
	=
	r_h^{2-d}
	\left[
	\frac{d-2}{d}\log\delta
	+
	{\cal O}(\delta^0)
	\right]~.
	\label{app_area_first_horizon}
\end{align}
The first area correction to the subtracted area density at relative order $1/R$ therefore grows logarithmically near the horizon but has a finite radial integral. At relative order $1/R^2$, the higher order correction $\Delta A^{(2)}(r)$ grows as $(\log\delta)^2$ for $d>3$, while for $d=3$ the coefficient of the squared logarithm vanishes and the growth is only logarithmic, so the radial integral remains finite in both cases.

\bibliographystyle{JHEP}

\bibliography{heespherical}

\end{document}